\documentclass[11pt]{article}
\usepackage[letterpaper,margin=1.02in]{geometry}
\usepackage[T1]{fontenc}
\usepackage{lmodern,amsmath,amssymb,amsthm,mathtools,microtype}
\usepackage{array}
\usepackage{needspace}
\newcounter{boxedexperiment}
\newcounter{boxedalgorithm}
\newcounter{boxedconstruction}
\newcounter{boxedreduction}
\newsavebox{\procedurecontent}
\newenvironment{procedurebox}{%
  \par\addvspace{7pt}\noindent\begingroup
  \setlength{\fboxsep}{7pt}\setlength{\fboxrule}{0.45pt}%
  \begin{lrbox}{\procedurecontent}\begin{minipage}{\dimexpr\linewidth-2\fboxsep-2\fboxrule\relax}%
  \setlength{\parindent}{0pt}\setlength{\parskip}{0pt}%
}{%
  \end{minipage}\end{lrbox}\fbox{\usebox{\procedurecontent}}\par\endgroup\addvspace{7pt}%
}
\newcommand{\procedureheading}[1]{\noindent\textbf{#1}\par\smallskip}
\newenvironment{proceduresteps}{\setlength{\leftmargini}{1.42em}\begin{enumerate}\setlength{\itemsep}{3pt}\setlength{\parsep}{0pt}\setlength{\topsep}{3pt}}{\end{enumerate}}
\usepackage[hidelinks]{hyperref}
\hypersetup{pdftitle={The Black-Box Complexity of VOLE Pseudorandom Correlation Functions over Fields and Rings},pdfauthor={Linfeng Zhou}}
\newtheorem{theorem}{Theorem}[section]
\newtheorem{lemma}[theorem]{Lemma}
\newtheorem{corollary}[theorem]{Corollary}
\newtheorem{informaltheorem}{Informal Theorem}
\theoremstyle{definition}
\newtheorem{definition}[theorem]{Definition}
\newcommand{\F}{\mathbb F}
\newcommand{\E}{\mathbb E}
\newcommand{\Prb}{\Pr}
\newcommand{\negl}{\operatorname{negl}}
\newcommand{\va}{\boldsymbol a}
\newcommand{\vb}{\boldsymbol b}
\newcommand{\vc}{\boldsymbol c}
\title{The Black-Box Complexity of VOLE Pseudorandom Correlation Functions over Fields and Rings}
\author{
    Linfeng Zhou\\
    \texttt{daniel.linfeng.zhou@gmail.com}
}
\date{}
\begin{document}
\maketitle

\begin{abstract}
A pseudorandom correlation function (PCF) lets two parties expand short seeds at adaptively chosen indices into correlated randomness. For two-party vector oblivious linear evaluation (VOLE), the sender obtains random $\va,\vb$ and the receiver obtains $x$ and $\vc=x\va+\vb$, with exposed-seed security. Known symmetric-key constructions use secret replication, evaluating one term per scalar.

Over a finite field $\F_q$ with $x$ uniform on public $X\subseteq\F_q$, our batch query tradeoff shows that an efficient VOLE-PCF from pseudorandom functions (PRFs) exists in our black-box model if and only if $|X|$ is eventually polynomially bounded, using only sampling access to $X$. Otherwise, we exclude fixed-length VOLE correlation generators whenever the sender seed and setup query record have an efficiently decodable encoding of at most $L\log_2 q-1$ bits for $L$ outputs.

Over any nonzero finite associative ring $R$ with identity, support size no longer suffices: for any public, efficiently samplable distribution on $R$, an efficient VOLE-PCF from PRFs exists in our model if and only if an oracle-free uniform PPT algorithm outputs predictions $(g,z)\in R^2$ whose matches $xg=z$ generate $(R,+)$ with overwhelming probability for an independent $x$. For uniform $x\in R$, this becomes an eventual polynomial bound on $\min\{t:\langle g\in R:|Rg|\le t\rangle_+=R\}$, with a decomposition-free construction. Necessity extends to OWFs and doubling PRGs under per-parameter reductions uniform across implementations against query-bounded, locally unbounded distinguishers. Relative to a random length-preserving function and $\mathsf{TQBF}$, PRFs exist almost surely, yet uniform PPT VOLE-PCFs still require polynomial-size, possibly nonuniform, lists with this covering property.
\end{abstract}


\section{Introduction}

Many protocols for secure computation rely on large batches of correlated randomness generated before the parties process their inputs. A pseudorandom correlation generator (PCG) compresses a fixed batch into short seeds that the parties expand locally~\cite{BCGI18,BCGIKS19}. A pseudorandom correlation function (PCF) supports random access~\cite{BCGIKS20}: after a single setup, the parties can evaluate any polynomial number of adaptively chosen indices on demand while returning consistent outputs on repeated requests.

We study two-party vector oblivious linear evaluation (VOLE)~\cite{Roy22,KOR23,IKR26}. Fix a public set $X\subseteq\F_q$ of $m\ge2$ scalars. On $L$ distinct indices, the ideal correlation gives the sender independent uniform vectors $\va,\vb\in\F_q^L$, called the slope and intercept, and gives the receiver a single independent uniform scalar $x\in X$ together with $\vc=x\va+\vb$. Before setup, an adversary chooses whether to corrupt the sender, the receiver, or neither party. If it corrupts a party, it receives that party's seed and may then request the other party's outputs at adaptively chosen indices. See Section~\ref{sec:pcf-security} for the formal security experiments. Given the sender seed, the real scalar must be indistinguishable from an independent sample from $X$, and given the receiver seed, the real slope must be indistinguishable from an independent uniform vector.

Efficient constructions for compressing VOLE correlations over large fields and rings are known from structured algebraic assumptions such as variants of learning parity with noise (LPN)~\cite{BCGIKS19,BCGIKS20,BCMRS25} and a variant of decisional composite residuosity (DCR)~\cite{DKRS26}. To avoid structured algebraic assumptions and rely only on standard lightweight primitives, it is natural to ask what can be achieved using only black-box access to symmetric-key primitives such as one-way functions (OWFs), pseudorandom generators (PRGs), and pseudorandom functions (PRFs), defined in Definitions~\ref{def:owf}--\ref{def:prf}.

\Needspace{8\baselineskip}
\paragraph{The Cost of Secret Replication.}
The standard approach to VOLE from a PRF is secret replication~\cite{Roy22,KOR23,IKR26}. The sender holds one PRF key for every $u\in X$, while the receiver holds all keys except the one indexed by $x$. At each public index, denoting the output under key $u$ by $r_u$, the parties locally compute
\[
 a=\sum_{u\in X}r_u,\qquad b=-\sum_{u\in X}u r_u,\qquad
 c=\sum_{u\ne x}(x-u)r_u .
\]
Because $xa+b=\sum_{u\in X}(x-u)r_u=c$ and the coefficient of $r_x$ vanishes, the receiver recovers $c$ without learning $r_x$. Replacing the keyed functions by independent random functions turns $r_x$ into a uniform mask for $a$, while the sender's seed reveals nothing about which key the receiver lacks.

Although tree-based key derivation and puncturing compress both parties' storage~\cite{IKR26}, the sender still evaluates all $m$ contributions at every index. Over $\F_{2^\lambda}$, evaluation is efficient for polynomial-size $X$ but exponential for $X=\F_{2^\lambda}$. Ishai, Krawczyk and Rabin (IKR)~\cite{IKR26} ask whether symmetric cryptography suffices for general VOLE-PCGs and how the cost of VOLE-style PCFs depends on the scalar bit length and the number of parties. Can a different black-box construction from symmetric primitives avoid this linear dependence on domain size? More broadly, what algebraic and distributional properties determine whether a VOLE correlation admits an efficient VOLE-PCF? We focus on two-party PCFs and answer this question across finite fields and general finite associative rings.

\paragraph{What Changes over a Ring?}
For a uniform scalar on a field subset, we show that a polynomial bound on $m$ is both necessary and sufficient in our model. Does domain size remain the governing barrier for VOLE over rings, including residue rings, Galois rings, and module or matrix rings studied in recent protocols~\cite{CL26,DKRS26,Hasler26}?

In secret replication, the receiver omits a key because its contribution vanishes at the receiver's scalar $x$. To see what can vanish over an arbitrary ring, fix the receiver's output $(x,c)$ at an index. Shifting the sender's output $(a,b)$ to $(a+g,b-z)$ preserves correctness exactly when $xg=z$. Over a field, predicting this product for any nonzero $g$ uniquely determines $x$ and thus amounts to guessing the scalar. Over a ring with zero divisors, however, many scalars can share the same product with $g$. For example, a uniform diagonal matrix in $M_\lambda(\F_2)$ has as many possible values as a uniform element of $\F_{2^\lambda}$, yet its product with any matrix unit takes only two possible values. Which products must we predict to mask the entire slope? Our answer characterizes feasibility via the additive group of the ring.

\paragraph{Why Random Access Matters.}
A defining feature of a PCF is that setup executes before any indices are known, fixing seeds whose size cannot grow with the number of evaluations. We can therefore select a polynomial-size batch of $L$ indices whose ideal slope vector carries strictly more entropy than the sender's seed and the entire setup query record combined, and ask whether local evaluation can supply this extra entropy while hiding both $x$ and $\va$. Because a fixed-length PCG may allow setup to perform work proportional to $L$, our argument excludes fixed-length VOLE-PCGs only under an explicit encoding bound tying the sender seed and setup query record to $L$.

\subsection{Our Results}\label{sec:results}

As a technical starting point, we first establish a batch query bound over finite fields and bounded-encoding VOLE-PCGs. Our main result then characterizes feasibility for arbitrary public, efficiently samplable scalar distributions on finite associative rings. From any efficient VOLE-PCF in our model we extract an oracle-free uniform PPT generator of product-prediction lists covering an independent scalar with overwhelming probability, and conversely such a generator gives a VOLE-PCF from PRFs. We next derive an explicit ideal-size criterion for uniform scalars on rings together with a decomposition-free construction, and finally revisit the covering-list condition under standard uniform PPT security relative to a common oracle.

\Needspace{5\baselineskip}
Throughout, an efficient PCF has uniform PPT setup and deterministic polynomial-time evaluation under the public representation, sampling, and index assumptions of Section~\ref{sec:vole}. Setup may correlate the seeds arbitrarily, and security allows passive corruption of either party with exposure of its seed together with adaptive index requests.

For Results~\ref{inf:field}--\ref{inf:ring}, distinguishers make polynomially many primitive queries and may perform unrestricted local computation. For fixed advantage and index bounds, a fully black-box reduction must work uniformly for all such distinguishers, whereas our semi-black-box reduction may depend on the distinguisher, following the BNB quantifier order of Baecher, Brzuska and Fischlin~\cite{BBF13}. In both cases, the reduction and its starting parameter $\lambda_0$ are fixed before the implementation, leaving open security notions that fix the implementation first and restrict only to PPT adversaries. Result~\ref{inf:relative} addresses PPT security relative to an auxiliary language oracle. Section~\ref{sec:reduction-convention} states these guarantees formally and compares them with earlier definitions.

\Needspace{12\baselineskip}
\pdfbookmark[3]{Result 1. VOLE-PCFs over Fields}{resultfield}
\subsubsection*{Result 1. VOLE-PCFs over Fields}

\begin{informaltheorem}[Finite fields]\label{inf:field}
Let $x$ be uniform on $m$ elements of $\F_q$. Under either convention an efficient VOLE-PCF from PRFs exists if and only if $m$ is eventually bounded by a polynomial in the security parameter. The same necessary condition holds for constructions from OWFs and length-doubling PRGs.
\end{informaltheorem}

Quantitatively, let $S$ bound the joint encoding length in bits of the sender seed and the setup query record. We include the record because setup may have learned answers reused during evaluation. Let $T$ bound the number of distinct sender queries across $L=S+\lambda+1$ indices. Let $\nu_A$ and $\nu_B$ denote the scalar and vector privacy distinguishing advantages over a random table, and let $\epsilon$ be the expected correctness error. Whenever $T(\nu_A+2\epsilon)+\nu_B$ is negligible, Theorem~\ref{thm:main} yields
\[
       T\ge (1-\negl(\lambda))m,\qquad
       \frac{T}{L}=\Omega\!\left(\frac{m}{S+\lambda+1}\right).
\]
The second inequality provides an amortized lower bound per index in the batch rather than a direct $\Omega(m)$ per-evaluation lower bound. When $m$ has no eventual polynomial bound, Corollary~\ref{cor:bb} shows that this tradeoff contradicts the reduction guarantee infinitely often. For a fixed-length VOLE-PCG of output length $L$ and joint encoding bound $S$, Corollary~\ref{cor:pcg-boundary} likewise excludes uniform $x$ in this regime whenever $S\le L\log q-1$, with base-$2$ logarithms throughout. Short seeds alone do not imply this inequality. Conversely, for polynomially bounded $m$, IKR~\cite{IKR26} give a PCF for a public subset even over a large field, and Section~\ref{sec:field-positive} shows that sampling access to $X$ suffices without explicit enumeration or field inversion.

\Needspace{9\baselineskip}
\pdfbookmark[3]{Result 2. A Characterization over Rings}{resultlists}
\subsubsection*{Result 2. A Necessary and Sufficient Condition over Rings}
For a uniform scalar in $\F_{2^\lambda}$, a prediction $xg=z$ with $g\ne0$ succeeds with probability $2^{-\lambda}$. By contrast, for a uniform diagonal matrix $x$ in $R=M_\lambda(\F_2)$ and each matrix unit $E_{ij}$, we have
\[
 xE_{ij}=x_{ii}E_{ij}\in\{0,E_{ij}\}.
\]
Listing both possible products for every matrix unit takes only $2\lambda^2$ pairs. For every diagonal $x$, the first components of the correct predictions generate $(R,+)$, allowing random additive combinations to mask the entire slope vector.

In a secure linear replication scheme over a field, the columns hidden from a coalition must span the kernel of its observation map on the output space~\cite{BBGHIN21}. For VOLE over a ring, the additive kernel of $(a,b)\mapsto xa+b$ consists of the pairs $(g,-xg)$, and the challenge is to extract suitable pairs when there is no linear representation to inspect. We show that the same covering condition is necessary and sufficient even for arbitrarily correlated seeds and nonlinear, adaptive evaluation.

\Needspace{9\baselineskip}
\begin{informaltheorem}[Predicting products $xg$]\label{inf:predictions}
Let $x$ have any public, efficiently samplable distribution on a nonzero finite associative ring $R$ with identity. An efficient VOLE-PCF from PRFs exists under either convention if and only if a uniform PPT algorithm without oracle access can output a list $\mathcal L$ of pairs $(g,z)\in R^2$ such that, for an independent sample of $x$,
\[
 \Prb_{\mathcal L,x}\!\left[\langle g:(g,z)\in\mathcal L,\ xg=z\rangle_+=R\right]
 \ge 1-\negl(\lambda).
\]
Here $\langle U\rangle_+$ denotes the additive subgroup generated by $U$.
\end{informaltheorem}

We say that $\mathcal L$ \emph{covers} $x$ when the generated subgroup equals $R$. The generator may predict several products for the same $g$ and need not test coverage. Theorem~\ref{thm:lists} extracts such a generator from any efficient construction satisfying our semi-black-box guarantee for PRFs, OWFs, or doubling PRGs by tracking the additive subgroup already covered for each scalar and extracting new directions modulo that subgroup. Conversely, Construction~\ref{con:list} turns any such generator into a fully black-box construction from PRFs. This equivalence characterizes feasibility, though it need not preserve seed lengths or evaluation costs.

\Needspace{13\baselineskip}
\pdfbookmark[3]{Result 3. Uniform Scalars over Rings}{resultring}
\subsubsection*{Result 3. Uniform Scalars over Rings}
For uniform $x\in R$, the product $xg$ is uniform on the principal left ideal $Rg=\{yg:y\in R\}$. A polynomial-size list can predict products for elements with small images $Rg$, but rarely matches elements with large images. Define
\[
 K_R=\min\{t:\langle g\in R: |Rg|\le t\rangle_+=R\}.
\]

\begin{informaltheorem}[Uniform scalars on finite rings]\label{inf:ring}
For uniform $x\in R$, an efficient VOLE-PCF from PRFs exists in our model if and only if $K_R$ is eventually bounded by a polynomial. Given an eventual polynomial upper bound on $K_R$, the construction needs no supplied decomposition of $R$.
\end{informaltheorem}

We prove $K_{\F_q}=q$ for fields, $K_{M_d(\F_q)}=q^d$ for matrix rings with $d\ge 1$, and $K_{\mathbb Z/N\mathbb Z}=\max_i p_i^{e_i}$ for $N=\prod_i p_i^{e_i}$ with distinct primes. In particular, $\mathbb Z/2^\lambda\mathbb Z$ has residue field $\F_2$ yet threshold $2^\lambda$. Section~\ref{sec:rings} establishes these formulas, shows in Theorem~\ref{thm:ring-class} that necessity extends to OWFs and doubling PRGs, and constructs a covering list from any polynomial upper bound on $K_R$ without computing $K_R$ or verifying the bound.

Even on the same ring at full support, the distribution weights can flip feasibility. On $R=M_\lambda(\F_2)$, uniform $x$ has threshold $2^\lambda$ and is ruled out in our model. Yet sampling a uniform diagonal matrix with probability $1-2^{-\lambda}$ and a uniform element of $R$ otherwise retains full support $R$ while being covered by the $2\lambda^2$ matrix-unit predictions with probability at least $1-2^{-\lambda}$, giving an efficient PCF from PRFs by Informal Theorem~\ref{inf:predictions}.

\Needspace{11\baselineskip}
\pdfbookmark[3]{Result 4. Relativized Separations}{resultoracle}
\subsubsection*{Result 4. Relativized Separations}
Because Results~\ref{inf:field}--\ref{inf:ring} rely on reductions that work uniformly across implementations and allow unrestricted local computation by the distinguisher, we also study security against uniform PPT adversaries with common oracle access. Here the obstruction must rule out even nonuniform covering lists, since the absence of a uniform oracle-free generator alone would not suffice.

\begin{informaltheorem}[Relativized separation]\label{inf:relative}
Let $F$ be a random length-preserving function and $\mathcal H=(F,\mathsf{TQBF})$, with the language of true quantified Boolean formulas fixed independently of $F$. With probability 1, OWFs, PRGs, and PRFs exist relative to $\mathcal H$. At the same time, for every uniformly specified family, a secure uniform PPT VOLE-PCF relative to $\mathcal H$ requires a sequence of polynomial-size lists covering an independent scalar with overwhelming probability, even allowing nonuniform choice of the lists. This rules out the field families excluded by Informal Theorem~\ref{inf:field} and the uniform ring families excluded by Informal Theorem~\ref{inf:ring}.
\end{informaltheorem}

Theorem~\ref{thm:relative-general} proves this separation for general distributions, and Corollary~\ref{cor:relative-uniform} deduces both uniform cases by counting. Under our index-encoding assumption, the existence of such lists with overwhelming coverage probability also suffices relative to $\mathcal H$, since both parties can select a list using $\mathsf{TQBF}$ by Section~\ref{sec:oracle-separation}, whereas Result~\ref{inf:predictions} requires an oracle-free list generator.


\Needspace{11\baselineskip}
\subsection{Concurrent Work}\label{sec:concurrent}

In concurrent and independent work, Couteau and Migliaro~\cite{CM26} study VOLE-PCFs in the random oracle model (ROM). Both works condition on setup and receiver queries, relate resampling to single-query changes, and combine scalar hiding with vector privacy to rule out VOLE-PCFs over superpolynomial-size fields. For uniform scalars in $\F_q$, Couteau and Migliaro establish an $\Omega(q)$ oracle-query lower bound per evaluation under their sample and query bounds and negligible correctness error, matching Roy's construction~\cite{Roy22} up to constants for polynomial-size fields. Our Theorem~\ref{thm:main} instead gives a batch bound $T\ge(1-\negl(\lambda))m$ and an amortized bound $\Omega(m/(S+\lambda+1))$ per index for uniform scalars on arbitrary public subsets $X\subseteq\F_q$ of size $m$ with $L=S+\lambda+1$ and negligible $T(\nu_A+2\epsilon)+\nu_B$. See Section~\ref{sec:results}. Their basic experiments use random inputs, take the scalar as an input to setup, and omit it from the receiver output, whereas we allow adaptive index requests and include a scalar determined by the receiver seed and primitive implementation. They also discuss chosen inputs and treat subfield VOLE and statistical non-interactive reductions. For fixed-length VOLE-PCGs, their impossibility result applies when the output length satisfies $n\ge N_0$, subject to their query and correctness requirements, where $N_0$ is determined by the security parameter, the setup query bound, and the bit lengths of the scalar and setup randomness. In contrast, our Corollary~\ref{cor:pcg-boundary} uses the joint padded encoding bound $S\le L\log q-1$ of the sender seed and setup query record.

Their quotient-field reduction~\cite{CM26} applies to finite commutative rings with a superpolynomial-size quotient field, leaving cases such as $\mathbb Z/2^\lambda\mathbb Z$, noncommutative matrix rings $M_d(\F_q)$ for $d\ge 2$, and arbitrary scalar distributions outside that argument. Our product-prediction characterization applies to finite associative rings and general efficiently samplable scalar distributions. For uniform scalars, it yields the algebraic threshold $K_R$ and a decomposition-free construction. Whereas they derive a conditional PPT impossibility in the ROM under $\mathsf P=\mathsf{PSPACE}$, we give per-parameter black-box separations for OWF, doubling-PRG, and PRF interfaces and an almost-sure separation against uniform PPT adversaries for general non-coverable distributions relative to $(F,\mathsf{TQBF})$.

\Needspace{8\baselineskip}
\section{Technical Overview}

In this section, we outline the main techniques behind our field lower bound, our product-prediction characterization over rings, our decomposition-free ring construction, and our relativized separation.

\subsection{From VOLE Correctness and Scalar Privacy to Product Equations}

Fix a public batch of $L$ distinct indices and replace the primitive by a random table $O$ with independent uniform answers. Suppose two correct sender evaluations produce outputs $(\va,\vb)$ and $(\va',\vb')$ while the receiver's output $(x,\vc)$ remains unchanged. Subtracting the two VOLE equations at each coordinate $v$ gives
\begin{equation}\label{eq:difference}
 x(a'_v-a_v)=b_v-b'_v ,
\end{equation}
producing a product prediction $(g,z)=(a'_v-a_v,b_v-b'_v)$.

To isolate local changes to the sender's evaluation without assuming any internal structure of the PCF, let $W$ record setup and the receiver's execution, including both seeds, all queries and replies, and the setup randomness, and let $K$ be the set of oracle inputs queried in those executions. Conditioning on $W$ fixes $(x,\vc)$ and, by Lemma~\ref{lem:random-table-transcript}, leaves all entries outside $K$ independent and uniform. Neither distinguisher receives $W$. Let $T$ and $T_B$ bound the numbers of distinct sender and receiver queries on the batch, let $\epsilon$ be the expected correctness error, and let $\nu_A,\nu_B$ denote the scalar and vector privacy distinguishing advantages over a random table, as defined in Definition~\ref{def:marginal}.

The scalar distinguisher $\mathcal D_A$ receives $(s_A,y)$, where $y$ is either the receiver's scalar $x$ in the real experiment or an independent uniform element $Y\in X$ in the ideal experiment. To distinguish them, $\mathcal D_A$ runs the sender twice, ordering distinct queries by first occurrence, samples a uniform position $j\in[T]$ using the bounded sampler of Algorithm~\ref{alg:scalar}, rejecting on failure or an unused position, and on the second run substitutes an independently sampled uniform answer at that position, which is reused on repeated queries to that input. Whenever the slope changes, $\mathcal D_A$ tests Eq.~\eqref{eq:difference} with $y$ at the first changed coordinate.

When the selected input lies outside $K$, the prefix before its first query determines the input without revealing its answer. For the analysis, consider the auxiliary resampling of Lemma~\ref{lem:adaptive}, which leaves the table unchanged if the position is unused or its input lies in $K$. This auxiliary resampling preserves the joint distribution of the table and $W$ even when subsequent queries adapt, so each execution has expected correctness error $\epsilon$. Let $E$ be the event that an exact uniform position in $[T]$ selects an input outside $K$ and resampling its answer alters $\va$. Coupling the bounded sampler to this position when sampling succeeds implies that, on $E$, the two substitutions agree, so whenever both runs are also correct the real scalar $x$ passes the product test. Over the random table and setup randomness, the probability that either run fails correctness is at most $2\epsilon$. Conversely, in the ideal experiment an independent uniform $Y\in X$ passes with probability at most $1/m$, since a nonzero slope difference determines a unique solution in $\F_q$. Accounting for the position sampler's failure probability $p_{\mathrm{fail}}\le 2^{-\lambda}/T$ gives
\[
 \Prb[E]\le 1/m+\nu_A+2\epsilon+2^{-\lambda}/T .
\]

\subsection{From Resampling Stability to the Field Lower Bound}

We next resample all entries outside $K$ simultaneously to obtain a slope $\va^*$. Comparing the original and fully resampled tables by replacing entries one at a time in a fixed order, every intermediate table has the original conditional distribution given $W$, with entries in $K$ fixed. At an input $u\notin K$, the adjacent pair has the same conditional distribution as the original table and a copy with only the answer at $u$ resampled. Although intermediate executions may follow different adaptive query paths, expressing each adjacent transition in terms of the original table and a single-entry resampling lets us fix the original table afterward. Any input never queried in the original execution contributes zero, and regrouping the remaining terms by first-query positions gives
\[
 \Prb[\va\ne\va^*]\le T \cdot \Prb[E]\le T\left(\frac1m+\nu_A+2\epsilon\right)+2^{-\lambda}.
\]

Given $(s_B,\mathbf y)$, where $\mathbf y$ is either the real slope $\va$ in the real experiment or an independent uniform vector $\mathbf U\in\F_q^L$ in the ideal experiment, the vector distinguisher $\mathcal D_B$ runs the receiver once to obtain its query table $V_B$. Because it knows neither the sender seed nor the setup query table $V_G$, it enumerates all $2^S$ padded encodings of $(s_A,V_G)$, including answers that setup later discarded, samples $T$ independent uniform answer blocks $\tau$, and simulates $A(s)$ for each valid pair $(s,V)$ consistent with $V_B$ using $V\cup V_B$ and $\tau$, resetting $\tau$ and the cache for each candidate. Only the receiver evaluation queries the actual table. Given that table and $W$, the simulation for the real pair $(s_A,V_G)$ has the same distribution as $\va^*$. Coupling this candidate with $\va^*$ shows that the resulting list $\mathcal V$ contains the real slope $\va$ with probability at least $\Prb[\va=\va^*]$, whereas $\mathbf U$ belongs to $\mathcal V$ with probability at most $2^S/q^L$. Figure~\ref{fig:tests} summarizes both distinguishers.

\begin{figure}[htbp]
\centering\small
\renewcommand{\arraystretch}{1.25}
\begin{tabular}{@{}>{\raggedright\arraybackslash}p{0.21\linewidth}>{\raggedright\arraybackslash}p{0.37\linewidth}>{\raggedright\arraybackslash}p{0.33\linewidth}@{}}
\hline
\textbf{Input and queries}&\textbf{Distinguisher}&\textbf{Proof}\\\hline
$\mathcal D_A$ on $(s_A,y)$\newline At most $2T$ queries&
Check the scalar equation for $y$ after changing one answer locally.&
Only changes outside $K$ contribute. Two correct runs then share the same receiver output.\\[3pt]
$\mathcal D_B$ on $(s_B,\mathbf y)$\newline At most $T_B$ queries&
Check $\mathbf y$ against a list obtained by simulating the sender locally.&
The encoding of $(s_A,V_G)$ gives one valid simulation. An independent uniform vector belongs to the list with probability at most $2^S/q^L$.\\\hline
\end{tabular}
\caption{The two distinguishers in Theorem~\ref{thm:main}. Neither receives the other seed or the setup transcript. Only the analysis fixes $W$.}\label{fig:tests}
\end{figure}

Theorem~\ref{thm:main} combines the two tests to obtain
\[
 T\left(\frac1m+\nu_A+2\epsilon\right)+\nu_B+\frac{2^S}{q^L}+2^{-\lambda}\ge1.
\]
For a PCF, $S$ is independent of $L$, so choosing $L=S+\lambda+1$ makes $2^S/q^L\le2^{-\lambda-1}$. For a fixed-length PCG, one bit of slack $S\le L\log q-1$ gives $2^S/q^L\le1/2$. In either case, whenever $m\ge8T$ and $\lambda\ge3$, at least one of $\nu_A$, $\nu_B$, and $\epsilon$ is at least $1/(4(3T+1))$, and Section~\ref{sec:separation} proves that all three must be negligible under either reduction guarantee.

\subsection{Why Support Size Fails over Rings}

Over a field, any nonzero difference $g$ in $xg=z$ determines $x$. Over a ring with zero divisors, multiplication need not be injective, so a single match may reveal only partial information about $x$, such as parity in $\mathbb Z/8\mathbb Z$ or a single entry in the diagonal-matrix example of Section~\ref{sec:results}.

Accordingly, feasibility is governed by whether the first components of the correct predictions $(g,z)$ collectively generate $(R,+)$. Let $H_y(\mathcal L)=\langle g:(g,z)\in\mathcal L,\ yg=z\rangle_+$ be the matching subgroup defined in Section~\ref{sec:lists}. Whenever $H_x(\mathcal L)=R$, hidden random multiples of the matching elements mask the entire slope vector. Whenever $H_x(\mathcal L)$ is a proper subgroup of $R$, the additive quotient $R/H_x(\mathcal L)$ has size at least~$2$, leaving at least $2^L$ possible values for the projected slope vector.

\subsection{Necessity and Sufficiency of Product Predictions}

\paragraph{Necessity via Quotient Extraction.}
The list generator simulates each trial locally with a fresh setup and random table using no external oracle. On its second run it substitutes an independently sampled answer at a uniformly sampled position in $[T]$, recording all $L$ pairs $(a'_v-a_v,b_v-b'_v)$, or none if sampling fails or the position is unused. Correctness concerns the scalar in that simulation, whereas we need the accumulated list $\mathcal L_j$ after $j$ trials to cover an independent sample $Y\sim\chi$ from the public scalar distribution $\chi$.

Let $p_j$ be the probability that $H_Y(\mathcal L_j)$ is proper, and set $\Phi_j=\E\log [R:H_Y(\mathcal L_j)]$. Let $b_R$ be the bit length of a ring element so that $|R|\le 2^{b_R}$. Then $p_j\le\Phi_j\le b_R p_j$, and Section~\ref{sec:extract} bounds the decrease in this potential through three comparisons:
\begin{itemize}
\item \emph{Coverage.} Scalar privacy relates $p_j$ to the probability of incomplete coverage for the real scalar $x$ in a fresh PCF experiment, independently of $\mathcal L_j$.
\item \emph{Projected membership.} When $H_x(\mathcal L_j)$ is proper, project the slope modulo this subgroup. If full resampling preserves the projection, the vector test finds it among at most $2^S$ candidates, whereas an independent uniform vector passes with probability at most $2^{S-L}$. Otherwise, Lemma~\ref{lem:elimination} bounds projected disagreement by $T$ times the probability that a single random change outside $K$ alters the projection, and on such a change two correct runs produce a matching $g$ outside $H_x(\mathcal L_j)$.
\item \emph{Enlargement.} Scalar privacy compares this enlargement event for $x$ and for $Y$. In the ideal experiment, the new pairs have the exact distribution of the next local trial, and whenever the subgroup grows, the logarithm of its index decreases by at least~$1$, bounding the ideal growth probability by $\Phi_j-\Phi_{j+1}$.
\end{itemize}
Together these comparisons produce the contraction recurrence of Eq.~\eqref{eq:missing}, which shrinks $\Phi_j$ by a factor $1-1/(b_R T)$ per trial up to the round acceptance-probability differences $\Delta_{i,j}$, the expected correctness error term $2\epsilon$, and $O(2^{-\lambda})$ sampling and encoding errors. To invoke Lemma~\ref{lem:averaged} via a single uniform test of each type even as the number of rounds grows, we sample a round with the geometric weights of the iterated recurrence, using a power-of-$2$ step probability $\alpha=2^{-\lceil\log(b_R T)\rceil}$ sampled with uniform random bits. The resulting combined test $\mathcal D_i$ has acceptance-probability difference $\Delta_i=\sum_{j=0}^{N-1}\alpha(1-\alpha)^{N-1-j}\Delta_{i,j}$, so bounding its distinguishing advantage $|\Delta_i|$ via Lemma~\ref{lem:averaged} controls $p_N$, and after $N=2\lambda b_R T$ trials the initial potential contributes at most $b_R e^{-\lambda}$.

\paragraph{Sufficiency from Product Predictions.}
Construction~\ref{con:list} assigns two independent PRF keys to each prediction $(g,z)$: a slope row contributing $(rg,-rz)$ to the sender and $r(xg-z)$ to the receiver, which requires no key for the receiver when $xg=z$, and an auxiliary row contributing $(0,-r'g)$ and $-r'g$, respectively. Because integer multiples in $(R,+)$ commute with left multiplication by $x$, these identities hold even in noncommutative rings. Replacing hidden rows by random functions and coupling the coefficients to uniform residues masks the slope on $H_x(\mathcal L)=R$ under receiver corruption, supplies an independent intercept mask when neither party is corrupted, and leaves the sender's seed independent of $x$ under sender corruption. Section~\ref{sec:construct} bounds the statistical error from finite-bit coefficients by $2^{-\lambda}$ per row at each new index.

\subsection{Uniform Scalars on Rings and Separation with a Common Oracle}

\paragraph{Uniform Scalars and Idempotent Splitting.}
For uniform $x\in R$, each prediction $(g,z)$ matches with probability at most $1/|Rg|$. Let $J_t$ denote the additive subgroup generated by elements $g$ with $|Rg|\le t$. If $K_R>2D$, then any list of size at most $D$ must match at least one $g$ outside $J_{2D}$ to cover $x$, which occurs with probability less than $1/2$, proving necessity.

Conversely, given a polynomial upper bound $P$ on $K_R$, our goal is to decompose $R=\bigoplus_j Re_j$ with $|Re_j|\le P$. Once we sample all elements of these small left ideals, pairing each $g\in Re_j$ with every element of $Re_j$ lists every possible product $xg$. Starting with $e=1$, we split a summand $Re$ whenever sampling reveals more than $P$ distinct elements. Lemma~\ref{lem:split} shows that every primitive idempotent $f$ satisfies $|Rf|\le P$, so raising any element of $eRe$ to $P!$ gives an idempotent. When $|Re|>P$, two distinct maximal left ideals of $eRe$ guarantee that a uniform sample gives a nontrivial split with probability at least $P^{-2}$, without needing either ideal as input.

\paragraph{Relativized Separation via $\mathsf{TQBF}$.}
Theorem~\ref{thm:relative-general} addresses a single fixed oracle rather than an expectation over a random table. Before setup, a heavy-query learner records entries of $F$ whose conditional query probability in a combined experiment reaches a threshold $\theta$. Once no such entry remains, Lemma~\ref{lem:concentration} bounds the conditional variance of each relevant acceptance probability by $q_0\theta$, where $q_0$ bounds the query count. We then apply the list-extraction argument conditional on the learned record, using $\mathsf{TQBF}$ to compute conditional expectations and test projected membership in polynomial time. Concentration and the first Borel--Cantelli lemma prove the separation for almost every $F$, and Corollary~\ref{cor:relative-uniform} deduces the uniform field and ring cases by counting. Figure~\ref{fig:dependencies} traces the proof of each criterion.

\begin{figure}[!htbp]
\centering\small
\setlength{\tabcolsep}{5pt}
\renewcommand{\arraystretch}{1.16}
\begin{tabular}{@{}>{\raggedright\arraybackslash}p{.205\linewidth}>{\raggedright\arraybackslash}p{.355\linewidth}>{\raggedright\arraybackslash}p{.37\linewidth}@{}}
\hline
\textbf{Setting} & \textbf{Necessity} & \textbf{Sufficiency from PRFs}\\
\hline
Field subset\newline Result~\ref{inf:field} &
Resampling and counting give Theorem~\ref{thm:main}. Lemma~\ref{lem:averaged} transfers the bound to Corollary~\ref{cor:bb}. &
Sample the support and additive generators to form a list by Section~\ref{sec:field-positive}. Apply Construction~\ref{con:list}.\\[5pt]
General distribution\newline Result~\ref{inf:predictions} &
Apply Lemma~\ref{lem:elimination} modulo $H_x(\mathcal L_j)$. Iterating \mbox{Eq.~\eqref{eq:missing}} gives the list in Theorem~\ref{thm:lists}. &
Given a list, the hidden slope rows and the auxiliary rows of Construction~\ref{con:list} give Theorem~\ref{thm:lists}.\\[5pt]
Uniform scalar on a ring\newline Result~\ref{inf:ring} &
Theorem~\ref{thm:lists} and the match probabilities outside $J_{2D}$ give the bound on $K_R$. &
Lemma~\ref{lem:split} constructs a list from a bound on $K_R$. Theorem~\ref{thm:lists} gives the PCF in Theorem~\ref{thm:ring-class}.\\
\hline
\multicolumn{3}{@{}p{.98\linewidth}@{}}{\textbf{Fixed batches.} Corollary~\ref{cor:pcg-boundary} gives a sufficient condition for excluding fixed-length VOLE-PCGs.}\\[3pt]\hline
\multicolumn{3}{@{}p{.98\linewidth}@{}}{\textbf{Common oracle, Result~\ref{inf:relative}.} Conditional extraction with Lemma~\ref{lem:concentration} and Lemma~\ref{lem:pspace-subgroup} gives Theorem~\ref{thm:relative-general}, implying the uniform field and ring cases in Corollary~\ref{cor:relative-uniform}.}\\
\hline
\end{tabular}
\caption{Proofs of the feasibility criteria. Fixed batches and common oracles are treated separately.}\label{fig:dependencies}
\end{figure}

\Needspace{10\baselineskip}
\section{Related Work}\label{sec:related}

\paragraph{Correlation Compression.}
Boyle et al.~\cite{BCGI18,BCGIKS19} introduce fixed-length VOLE compression and PCGs for silent preprocessing, and construct PCFs from variable-density LPN~\cite{BCGIKS20}. Couteau et al.~\cite{CKMSSY26} study linearly shared correlations. Roy's small-field protocol~\cite{Roy22} underlies subsequent PRF-based VOLE constructions, and Kondi, Orlandi and Roy~\cite{KOR23} apply small scalar sets over large fields. IKR formalize secret replication, analyze key puncturing, and combine linear correlations with secret projections~\cite{IKR26}. Hidden rows also supply uniform masks in their linear-code construction~\cite{IKRfull}. Braun et al.~\cite{BCMRS25} construct PCFs for subfield VOLE from sparse LPN in the random oracle model, relying on a structured assumption beyond the symmetric-key interfaces considered here.

Replication of independent variables for linear correlations goes back to Gilboa and Ishai~\cite{GI99}. Cramer, Damg\aa rd and Ishai~\cite{CDI05} lower-bound the number of independent variables in their generic conversion model even with nonlinear local maps and a fixed assignment of replicated secrets. For a fixed linear representation over a field, the security criterion of~\cite{GI99}, restated in~\cite{BBGHIN21}, requires hidden columns to span the observation-map kernel $\{(g,-xg)\}$. Theorem~\ref{thm:lists} starts with no replicated-secret assignment and extracts an $x$-independent generator from arbitrary adaptive oracle algorithms with correlated seeds.

\paragraph{VOLE over Rings.}
Kondi combines VOLE over distinct small prime fields via the Chinese remainder theorem and notes an implicit PCF in a signing protocol~\cite{Kondi26}. See also~\cite{IKR26}. Cascudo and Liu exploit slope subrings in Galois rings and analyze low-digit guesses~\cite{CL26}. Hasler~\cite{Hasler26} uses a multiplication image to bound guessing a module offset, whereas our uniform-scalar criterion characterizes when elements with small images generate $(R,+)$. Weak VOLE-PCFs over rings under structured assumptions appear in Dutta et al.~\cite{DKRS26}, who use weak PRFs, including an inner-product-membership weak PRF, together with Sparse-Power DCR derived from DCR under the generalized Riemann hypothesis, and in Hasler~\cite{Hasler26} under public-coin subgroup indistinguishability. For computing orthogonal primitive idempotents, Eberly and Giesbrecht~\cite{EG00} treat finite-dimensional algebras over finite fields and Barcau and Pa\c{s}ol~\cite{BP24} treat finite commutative rings, whereas Lemma~\ref{lem:split} splits arbitrary finite rings with identity from a bound on $K_R$.

\paragraph{Black-Box Lower Bounds.}
Alon, Dinur and Venkitasubramaniam~\cite{ADV26} test consistency with a candidate key and short strings in a lower bound for weak PRFs from PRGs. Hajiabadi et al.~\cite{HLOW24} enumerate candidate keys and query records for private-key inner-product functional encryption, assuming dimension $n\ge3$, superpolynomial $q^n$, and multiple functional keys. Because VOLE provides only one receiver seed, we bridge the gap via scalar privacy and resampling stability, related to~\cite{OSSS05,BBLM05}. Garg et al.~\cite{GMMM18} rule out certain round-preserving extensions of independent bit OTs. For relativized separations we adapt the heavy-query learner of~\cite{BM09,MP12}, as well as~\cite{MMP12,MMNPS16}.

\Needspace{10\baselineskip}
\section{Preliminaries and Security Model}\label{sec:model}

Throughout this paper, $\lambda$ denotes the security parameter and $[n]=\{1,\ldots,n\}$. In PCF constructions and reductions, $n$ denotes the primitive instance length, which may differ from $\lambda$. We suppress public parameters, including $1^\lambda$ and, when applicable, $1^n$, when clear from context. All logarithms are to base~$2$. A nonnegative function is negligible if, for every constant $c>0$, it is below $\lambda^{-c}$ for all sufficiently large $\lambda$, and an event holds with overwhelming probability if its failure probability is negligible. An eventual polynomial bound is a single polynomial bound valid for all sufficiently large $\lambda$. All algorithms are uniform unless stated otherwise. PPT denotes probabilistic polynomial time on every input, choice of random bits, and oracle, including the time to write queries and read answers.

\subsection{Primitives, Probability, and Finite Rings}\label{sec:primitive-security}

\paragraph{Cryptographic Primitives.}
For standalone primitives, we take $\lambda$ as the security parameter, require deterministic uniform polynomial-time evaluation, and take probabilities over the indicated samples and the algorithm's internal randomness. Relative to a fixed oracle, all algorithms, including adversaries, have oracle access to it~\cite[Def.~2.2]{RTV04}.

\begin{definition}[One-way function~\cite{HILL99}]\label{def:owf}
A deterministic uniform polynomial-time computable function $f:\{0,1\}^*\to\{0,1\}^*$ is a \emph{one-way function} (OWF) if for every uniform PPT inverter $\mathcal A$, sampling $z\in\{0,1\}^\lambda$ uniformly and letting $z'\leftarrow\mathcal A(1^\lambda,f(z))$,
\[
 \Prb\bigl[z'\in\{0,1\}^\lambda\land f(z')=f(z)\bigr]\le\negl(\lambda).
\]
\end{definition}

\begin{definition}[Length-doubling pseudorandom generator~\cite{HILL99}]\label{def:prg}
A deterministic uniform polynomial-time computable family $G_\lambda:\{0,1\}^\lambda\to\{0,1\}^{2\lambda}$ is a \emph{length-doubling pseudorandom generator} (doubling PRG) if for every uniform PPT distinguisher $\mathcal D$, sampling $s\in\{0,1\}^\lambda$ and $u\in\{0,1\}^{2\lambda}$ independently and uniformly,
\[
 \left|\Prb[\mathcal D(1^\lambda,G_\lambda(s))=1]-\Prb[\mathcal D(1^\lambda,u)=1]\right|\le\negl(\lambda).
\]
\end{definition}

\begin{definition}[Pseudorandom function~\cite{GGM86}]\label{def:prf}
A deterministic uniform polynomial-time computable keyed family $F_{\lambda,k}:\{0,1\}^\lambda\to\{0,1\}^\lambda$ is a \emph{pseudorandom function} (PRF) if for every uniform PPT distinguisher $\mathcal D$ with adaptive oracle access, sampling a uniform hidden key $k\in\{0,1\}^\lambda$ and an independent uniform function $\mathsf{RF}:\{0,1\}^\lambda\to\{0,1\}^\lambda$ that answers repeated queries consistently,
\[
 \left|\Prb[\mathcal D^{F_{\lambda,k}}(1^\lambda)=1]-\Prb[\mathcal D^{\mathsf{RF}}(1^\lambda)=1]\right|\le\negl(\lambda).
\]
\end{definition}

When Definitions~\ref{def:owf}--\ref{def:prf} are instantiated at primitive length $n$ in a PCF construction or reduction, we substitute $n$ for the standalone security parameter in the above challenges, and the reduction receives both $1^\lambda$ and $1^n$. In the black-box model of Section~\ref{sec:primitives}, all algorithms also have oracle access to an arbitrary primitive implementation $f$, which need not be efficient or secure, allowing evaluation on chosen inputs, seeds, or keys alongside the length-$n$ challenge.

\begin{theorem}[Relativizing implications among symmetric-key primitives]\label{thm:relativizing-implications}
Fix an oracle $\mathcal O$ to which all algorithms and adversaries have access. If an OWF secure against uniform PPT $\mathcal O$-adversaries exists relative to $\mathcal O$, then a length-doubling PRG with the same security convention exists relative to $\mathcal O$. If such a PRG exists, then a PRF secure against uniform PPT $\mathcal O$-adversaries exists relative to $\mathcal O$.
\end{theorem}
Both implications are standard relativizations of the constructions and security reductions of H\aa stad et al.~\cite[Thm.~6.3]{HILL99} and Goldreich et al.~\cite[Thm.~3]{GGM86}, respectively, together with the standard amplification of PRG stretch by iteration. In each reduction, access to the fixed oracle is retained by the construction and the reduction, and oracle queries by the adversary are answered using that oracle. These implications concern existence under standard computational security relative to a common oracle, not the per-parameter reduction guarantees defined below.

\paragraph{Probability, Random Tables, and Complexity.}
Lazy sampling generates an independent uniform answer at each new input and caches it on repeated queries. A coupling bounds the difference between acceptance probabilities by the probability of disagreement, whereas a hybrid argument telescopes differences between adjacent experiments. For discrete distributions $X$ and $Y$ on a finite set $\Omega$, their statistical distance is $\mathrm{SD}(X,Y)=\frac{1}{2}\sum_{\omega\in\Omega}|\Prb[X=\omega]-\Prb[Y=\omega]|$. In particular, reducing a uniform $k$-bit unsigned integer modulo any positive integer $d\le 2^k$ yields a distribution within statistical distance at most $d\cdot 2^{-k}$ from the uniform distribution on $\{0,\ldots,d-1\}$. Once a record is fixed to a positive-probability realization, we may condition on the record without separately naming its value.

The language $\mathsf{TQBF}$ of true quantified Boolean formulas is PSPACE-complete and fixed independently of the random function $F$. By Savitch's midpoint recursion~\cite{Savitch70}, reachability in a directed graph on at most $2^m$ vertices with polynomial-time decidable edges can be decided in polynomial space via recursive doubling of depth $m$, a method we apply to additive subgroup membership in Lemma~\ref{lem:pspace-subgroup}.

\begin{lemma}[Standard probability inequalities]\label{lem:prob-ineq}
The following inequalities hold for any probability space:
\begin{enumerate}
\item \emph{Markov's inequality.} For every nonnegative random variable $Z$ and every $t>0$, $\Prb[Z\ge t]\le \E[Z]/t$.
\item \emph{Chebyshev's inequality.} For every real-valued random variable $Z$ with finite variance and every $t>0$, $\Prb[|Z-\E[Z]|\ge t]\le \operatorname{Var}[Z]/t^2$.
\item \emph{First Borel--Cantelli lemma.} For every sequence of events $(E_j)_{j\ge 1}$ with $\sum_{j=1}^\infty \Prb[E_j]<\infty$, almost surely only finitely many events $E_j$ occur.
\end{enumerate}
\end{lemma}

\begin{lemma}[Conditional distribution of a random table]\label{lem:random-table-transcript}
Let $O$ be a table on a finite input universe $\mathcal U$, with independent uniform answers of public lengths $\ell(u)$ at $u\in\mathcal U$. Let $W$ be the complete record of an execution of oracle algorithms, including their initial inputs and internal randomness, all queries and answers, and outputs, where the initial inputs and randomness are independent of the table or are obtained within the recorded execution. Let $K$ be the set of inputs queried in that execution. For each realization $w$ of $W$ of positive probability, let $K(w)$ be its queried inputs. For any $J\subseteq\mathcal U\setminus K(w)$ and tuple $(z_u)_{u\in J}$ with $z_u\in\{0,1\}^{\ell(u)}$ for each $u\in J$,
\begin{equation}\label{eq:conditional-table}
 \Prb[(O(u))_{u\in J}=(z_u)_{u\in J}\mid W=w]
 =\prod_{u\in J}2^{-\ell(u)}.
\end{equation}
In particular, conditioned on $W=w$, the entries outside $K(w)$ are independent and retain their original uniform distributions.
\end{lemma}

This is the transcript property of random functions~\cite{MP12}, stated here with input-dependent answer lengths. Once the initial inputs and internal randomness are fixed, the execution is determined by the answers to its oracle queries, so every table agreeing with the recorded answers produces the same execution by replaying the queries in order. Conditioning on the record therefore imposes no constraint on the remaining entries, and their independent uniform distribution gives Eq.~\eqref{eq:conditional-table}.

\paragraph{Finite Rings and Additive Groups.}
Let $R$ be a finite associative ring with identity, possibly noncommutative. Let $Rg=\{yg:y\in R\}$ denote the principal left ideal generated by $g$, let $\langle U\rangle_+$ denote the additive subgroup generated by $U\subseteq R$, and let $R/H$ denote the additive quotient by $H$, which has index $[R:H]=|R|/|H|\ge 2$ whenever $H\ne R$. A homomorphism between finite additive groups has equal-size nonempty fibers, so for uniform $y\in R$ and $z\in Rg$ we have $\Prb[yg=z]=1/|Rg|$, and the sum of independent uniform elements sampled from cyclic subgroups $\langle g_i\rangle_+$ is uniform on $\langle\{g_i\}\rangle_+$. For $N=\prod_{i=1}^k p_i^{e_i}$ with distinct primes $p_i$, the Chinese remainder theorem identifies $\mathbb Z/N\mathbb Z$ with $\prod_{i=1}^k \mathbb Z/p_i^{e_i}\mathbb Z$. In any finite associative ring with identity, one-sided inverses are two-sided by finiteness of the multiplication maps, and every element has an idempotent power by eventual periodicity of its powers. Section~\ref{sec:split} also uses idempotents $e^2=e$ and corner rings $eRe$ with identity $e$: distinct maximal left ideals $I$ and $J$ of $eRe$ satisfy $I+J=eRe$, making the natural additive-group map $eRe\to (eRe)/I\times(eRe)/J$ surjective, while pairwise orthogonal idempotents $e_i$, satisfying $e_ie_j=0$ for $i\ne j$ and $\sum_i e_i=1$, give $R=\bigoplus_i Re_i$.

\subsection{VOLE, the PCF Interface, and Exposed-Seed Security}\label{sec:vole}\label{sec:pcf-security}

Let $R$ be a nonzero finite associative ring with identity and $\chi$ a scalar distribution on $R$. In the field case, VOLE takes $R=\F_q$ and $\chi$ uniform on a public subset $X\subseteq\F_q$ of size $m\ge2$, possibly $X=\F_q$~\cite[Def.~5]{IKR26}. For $L$ distinct indices, we sample $x\sim\chi$ and uniform $\va,\vb\in R^L$ independently, giving $(\va,\vb)$ to the sender and $(x,\vc)$ to the receiver with $\vc=x\va+\vb$ under left scalar multiplication. Conditioned on $(x,\vc)$, the slope $\va$ remains uniform on $R^L$.

A PCF consists of a randomized setup algorithm $G$ and deterministic local evaluation algorithms $A$ and $B$~\cite{BCGIKS20}, with a single triple $(G,A,B)$ fixed before choosing the implementation $f$ in the black-box model. Before any indices are specified, $G^f(1^\lambda)$ uses internal randomness independent of $f$ to generate seeds $(s_A,s_B)$, possibly querying $f$ to correlate the seeds arbitrarily, and the same seeds support any polynomial number of adaptive requests. At index $i$, $A^f(s_A,i)$ returns $(a,b)\in R^2$ and $B^f(s_B,i)$ returns $(x,c)\in R^2$, with the PCF interface requiring a single scalar determined by $(s_B,f)$ across all indices. On arbitrary implementations, the experiments apply the normalization of Appendix~\ref{app:details} even if a candidate's unnormalized outputs fail to respect this interface.

\paragraph{Public Representation, Sampling, and Indices.}
For computational results, the public families, samplers, index spaces, and length bounds are specified uniformly in polynomial time independently of the oracle. Ring elements have canonical encodings of polynomial bit length $b_R\ge1$ with $|R|\le2^{b_R}$ supporting efficient validity checks, equality, arithmetic, without requiring field inversion, and canonical encodings of $0$ and $1$. Whereas ideal challenges use exact samples from $\chi$ and the uniform distribution on $R$, public PPT samplers consume bounded random bits, fail with negligible probability, and are exact conditioned on success. We account for sampler failures, including a default scalar of $0$ even if $0$ lies outside the support of $\chi$, by coupling to the exact distribution.

For each polynomially bounded, uniformly polynomial-time computable $L(\lambda)$, an oracle-free uniform algorithm enumerates $L$ distinct public indices in polynomial time for all sufficiently large $\lambda$, where the algorithm and starting threshold may depend on $L$. A common public polynomial bounds the bit length of each transmitted index request, which governs reading time. Our positive constructions also use an efficient injection of the entire index space into $\{0,1\}^{\ell_I}$ for a public polynomial $\ell_I$ independent of the number of requests, which determines the required PRF input length, with all representations of an index sharing one cache entry and one image.

\Needspace{12\baselineskip}
\paragraph{Security with an Exposed Seed.}
We adopt adaptive access as in the strong PCF experiments of~\cite{BCGIKS20}, with a single shared scalar, and in both experiments a corrupted party exposes its real seed as in~\cite[Defs.~8--9]{BCGIKS19}. By contrast, the master-key formulation of~\cite{KOR23} uses random inputs and simulates the corrupted key. Fix $\lambda$, a candidate $(G,A,B)$, an implementation $f$, and a distinguisher $\mathcal D$ with oracle access to $f$ throughout. Experiment~\ref{exp:vole-pcf} specifies the real experiment $\mathsf{Real}^f_{\mathcal D}(1^\lambda)$ and the ideal experiment $\mathsf{Ideal}^f_{\mathcal D}(1^\lambda)$.

\begin{procedurebox}
\refstepcounter{boxedexperiment}\label{exp:vole-pcf}
\procedureheading{Experiment \theboxedexperiment. Exposed-seed security experiments $\mathsf{Real}^f_{\mathcal D}(1^\lambda)$ and $\mathsf{Ideal}^f_{\mathcal D}(1^\lambda)$}
\begin{proceduresteps}
\item \emph{Corruption choice.} $\mathcal D^f(1^\lambda)$ chooses a corruption mode $b\in\{\mathsf{none},\mathsf{send},\mathsf{recv}\}$, corresponding to no corruption, sender corruption, or receiver corruption.
\item \emph{Setup.} Except in $\mathsf{Ideal}^f_{\mathcal D}(1^\lambda)$ with $b=\mathsf{none}$, where the challenger makes no queries to $f$, the challenger runs $(s_A,s_B)\leftarrow G^f(1^\lambda)$ and reveals $s_A$ if $b=\mathsf{send}$, $s_B$ if $b=\mathsf{recv}$, and nothing if $b=\mathsf{none}$. In $\mathsf{Ideal}^f_{\mathcal D}(1^\lambda)$ with $b\in\{\mathsf{none},\mathsf{send}\}$, the challenger also samples $x\sim\chi$ once independently of setup and $f$.
\item \emph{Adaptive evaluation.} $\mathcal D^f$ adaptively requests indices $i$. Replies are cached on repeated indices and normalized via Appendix~\ref{app:details}, using the first normalized receiver scalar whenever $B$ is evaluated. On each new index $i$:
\begin{itemize}
\item In $\mathsf{Real}^f_{\mathcal D}(1^\lambda)$, compute $(a,b)=A^f(s_A,i)$ and $(x,c)=B^f(s_B,i)$. Return both outputs if $b=\mathsf{none}$, return $(x,c)$ if $b=\mathsf{send}$, and return $(a,b)$ if $b=\mathsf{recv}$.
\item In $\mathsf{Ideal}^f_{\mathcal D}(1^\lambda)$, if $b=\mathsf{none}$, sample independent uniform $a,b\in R$ and return $(a,b)$ and $(x,xa+b)$. If $b=\mathsf{send}$, compute $(a,b)=A^f(s_A,i)$ and return $(x,xa+b)$. If $b=\mathsf{recv}$, compute $(x,c)=B^f(s_B,i)$, sample an independent uniform $a\in R$, and return $(a,c-xa)$.
\end{itemize}
\item \emph{Output.} The experiment outputs $\mathcal D$'s final bit and accepts if and only if that bit is $1$.
\end{proceduresteps}
\end{procedurebox}

\begin{definition}[Exposed-seed VOLE-PCF security]\label{def:vole-pcf}
For a candidate VOLE-PCF $(G,A,B)$, a fixed implementation $f$, and a distinguisher $\mathcal D$ in Experiment~\ref{exp:vole-pcf}, define the acceptance-probability difference and the distinguishing advantage at $f$ by
\[
 \Delta_{\mathcal D}(f)
 :=\Prb[\mathsf{Real}^f_{\mathcal D}(1^\lambda)=1]-\Prb[\mathsf{Ideal}^f_{\mathcal D}(1^\lambda)=1],
 \qquad
 \mathsf{Adv}_{\mathcal D}(f):=|\Delta_{\mathcal D}(f)|,
\]
where probabilities are over all experiment and distinguisher randomness. When $f$ is replaced by a random table $O$ sampled inside Experiment~\ref{exp:vole-pcf}, linearity of expectation gives
\[
 \Prb[\mathsf{Real}^O_{\mathcal D}(1^\lambda)=1]-\Prb[\mathsf{Ideal}^O_{\mathcal D}(1^\lambda)=1]
 =\E_O[\Delta_{\mathcal D}(O)],
\]
and the distinguishing advantage of $\mathcal D$ over a random table is $|\E_O[\Delta_{\mathcal D}(O)]|$. Under standard computational security at a fixed oracle $f$, $(G,A,B)$ is secure if $\mathsf{Adv}_{\mathcal D}(f)\le\negl(\lambda)$ for every uniform PPT distinguisher $\mathcal D$, with all parties sharing access to the same fixed oracle in the relativized setting.
\end{definition}

Keeping $\Delta_{\mathcal D}(f)$ without absolute values lets us average over $O$ and combine weighted test rounds linearly before taking absolute values at the end. Section~\ref{sec:reduction-convention} specifies the black-box guarantees for query-bounded distinguishers.

\paragraph{Fixed-Length PCGs.}
In a fixed-length PCG, setup may depend on the batch $I$, and following the setup-and-expansion syntax of~\cite[Def.~3.1]{BCGI18}, each party expands its seed in a single deterministic call for all of $I$. Experiment~\ref{exp:vole-pcf} and Definition~\ref{def:vole-pcf} apply with Step~3 replaced by a single reply containing all batch outputs for $I$, and queries counted over the whole expansion.

\subsection{Random Tables and Black-Box Reductions}\label{sec:oracle-model}\label{sec:reduction-convention}

\paragraph{The batch and the table.}
A random table $O$ assigns independent uniform answers of public length $\ell(u)$ to uniquely encoded inputs $u$, with $f$ denoting a fixed realization and $\E_f$ denoting expectation over the sampling of the table. Public finite resource bounds, which are polynomial for efficient candidates, apply to every admissible input and reply sequence and define a finite universe $\mathcal U$ at each $\lambda$.

We fix a public batch $I=(i_1,\ldots,i_L)$ of distinct indices independently of setup and $O$, and let $(s_A,s_B)\leftarrow G^O(1^\lambda)$, $(\va,\vb)=A^O(s_A)$, and $(x,\vc)=B^O(s_B)$, suppressing $I$ in the evaluations. For query bounds, $G$ may also receive $I$. Malformed outputs and seeds are normalized to deterministic canonical defaults, with the normalized scalar at $i_1$ serving as the common scalar. See Appendix~\ref{app:details}.

\paragraph{Query records and transcripts.}
Let $T\ge1$ and $T_B\ge0$ bound the numbers of distinct oracle inputs queried by $A$ and $B$, respectively, over all of $I$, with a cache serving repeated queries even across indices. The partial tables $V_G$ and $V_B$ collect all distinct query-answer pairs from setup and receiver evaluation, respectively. We assume a public, injective, efficiently decodable padded encoding of $(s_A,V_G)$ of $S$ bits that recovers even entries discarded by setup, where for a PCF the bound $S$ is independent of $L$ and of subsequent enlargements of $\mathcal U$. See Appendix~\ref{app:details}.

For analysis, $W$ records the complete setup and receiver executions, including the setup randomness, both seeds, all queries and answers, and the receiver outputs, while $K=\operatorname{dom}V_G\cup\operatorname{dom}V_B$ collects the inputs queried in these executions. Neither $W$ nor $K$ is supplied to the distinguishers.

\begin{center}
\small
\begin{tabular}{@{}ll@{}}
\hline
Symbol & Meaning\\\hline
$I,L$ & public batch of distinct indices and its length\\
$m$ & size of the uniform scalar domain in the field case\\
$T,T_B$ & bounds on distinct queries by sender and receiver\\
$V_G,V_B$ & setup and receiver sets of query-answer pairs\\
$W$ & complete setup and receiver transcript\\
$K$ & oracle inputs queried in those executions\\
$S$ & length of padded encoding of sender seed and setup query table\\
$\epsilon(f),\epsilon$ & correctness error at fixed $f$ and expected correctness error $\E_f[\epsilon(f)]$\\
$\Delta_{\mathcal D}(f)$ & acceptance-probability difference $\Prb[\mathsf{Real}^f_{\mathcal D}(1^\lambda)=1]-\Prb[\mathsf{Ideal}^f_{\mathcal D}(1^\lambda)=1]$\\
$\nu_A,\nu_B$ & scalar and vector privacy distinguishing advantages over a random table\\\hline
\end{tabular}
\end{center}

\Needspace{14\baselineskip}
\begin{definition}[Batch correctness, scalar privacy, and vector privacy]\label{def:marginal}
On the fixed public batch $I=(i_1,\ldots,i_L)$, our lower bounds use three specializations of Experiment~\ref{exp:vole-pcf} in which the distinguisher requests all indices in $I$ and ignores any unused components:
\begin{itemize}
\item \emph{Batch correctness.} Under $b=\mathsf{none}$, the distinguisher requests $I$ and outputs $1$ if and only if $\vc\ne x\va+\vb$. In $\mathsf{Ideal}^f$ this probability is $0$, and in $\mathsf{Real}^f$ it equals $\epsilon(f):=\Prb[\vc\ne x\va+\vb\mid O=f]$, so $\Delta(f)=\epsilon(f)$. The expected correctness error over a random table is $\epsilon:=\E_f[\epsilon(f)]$.
\item \emph{Scalar privacy.} Under $b=\mathsf{send}$, requesting $I$ supplies $(s_A,x)$ in $\mathsf{Real}^f$ and $(s_A,Y)$ in $\mathsf{Ideal}^f$, where $Y\sim\chi$ is independent of setup and $f$. For a scalar distinguisher $\mathcal D_A$ acting on this pair with oracle access to $f$, its distinguishing advantage over a random table is $\nu_A:=|\E_f[\Delta_{\mathcal D_A}(f)]|$.
\item \emph{Vector privacy.} Under $b=\mathsf{recv}$, requesting $I$ supplies $(s_B,\va)$ in $\mathsf{Real}^f$ and $(s_B,\mathbf U)$ in $\mathsf{Ideal}^f$, where $\mathbf U\in R^L$ is uniform and independent of setup and $f$. For a vector distinguisher $\mathcal D_B$ acting on this pair with oracle access to $f$, its distinguishing advantage over a random table is $\nu_B:=|\E_f[\Delta_{\mathcal D_B}(f)]|$.
\end{itemize}
\end{definition}

Because all three tests are direct instances of Experiment~\ref{exp:vole-pcf}, any upper bound on distinguishing advantages in Definition~\ref{def:vole-pcf} immediately bounds $\epsilon$, $\nu_A$, and $\nu_B$.

\paragraph{Fully and Semi-Black-Box Reductions.}
Following the per-parameter approach of~\cite{MP12}, an admissible distinguisher $\mathcal D$ terminates on every admissible call, respects message formats and request bounds, outputs a bit, and may use unrestricted local computation while making only polynomially many primitive queries of polynomial length on every admissible input, even outside the support of an honest execution. Although both conventions allow nonuniform distinguishers, with code and advice fixed independently of $f$ and all randomness, our lower bounds already use uniform distinguishers without advice.

Fix the common request-length bound of Section~\ref{sec:vole}, and let $\delta$ range over efficiently specified inverse polynomials and $Q_I$ over public polynomial bounds on the number of requests, including repeated requests. Let $\mathcal B$ collect the polynomial bounds on the reduction's own time, communication, calls to the distinguisher, and primitive queries in both number and length, including challenge requests. The quantifier prefixes for the two guarantees below are
\[
\begin{aligned}
 \text{fully black-box}\quad
 &\forall\,(\delta,Q_I)\quad\exists\,(\mathcal R,\mathcal N,\beta,\lambda_0,\mathcal B)
   \quad\forall\,\lambda\ge\lambda_0\quad\forall\, f,\mathcal D,\\
 \text{semi-black-box}\quad
 &\forall\,(\delta,Q_I,\mathcal D)\quad\exists\,(\mathcal R,\mathcal N,\beta,\lambda_0,\mathcal B)
   \quad\forall\,\lambda\ge\lambda_0\quad\forall\,f .
\end{aligned}
\]
Whenever $\mathcal D$ achieves distinguishing advantage $|\Delta_{\mathcal D}(f)|\ge\delta(\lambda)$ at $f$, there exists a primitive length $n\in\mathcal N_\lambda\subseteq[\lambda^c,\lambda^C]$ with $0<c\le C$ such that the uniform PPT reduction $\mathcal R$ on $1^\lambda$, $1^n$, and the length-$n$ challenge satisfies:
\begin{itemize}
\item for an OWF, $\mathcal R$ finds an $n$-bit preimage with probability at least $\beta(\lambda)$.
\item for a PRG or PRF, $\mathcal R$ achieves distinguishing advantage at least $\beta(\lambda)$, up to negating its output bit.
\end{itemize}
Here $\beta$ is inverse polynomial. While the successful length $n$ may depend on $f$ and $\mathcal D$, the starting parameter $\lambda_0$ must work for all implementations, including those without efficient circuits.

In the fully black-box case, $\mathcal B$ depends only on $(\delta,Q_I)$. Under either convention, each interactive black-box call starts a fresh copy of $\mathcal D$ at the same parameter $\lambda$ with its fixed advice, independent randomness, the same $f$, and the request interface bounded by $Q_I(\lambda)$. The reduction relays the PCF messages while $\mathcal D$ retains direct access to $f$, and $\mathcal R$'s runtime counts its own computation, communication, calls, and direct queries. This excludes $\mathcal D$'s internal work, while Lemma~\ref{lem:averaged} accounts separately for $\mathcal D$'s polynomial query bound per call.

\Needspace{9\baselineskip}
\paragraph{Relation to Earlier Reduction Definitions.}
Reingold, Trevisan and Vadhan~\cite[Defs.~2.3--2.4]{RTV04} quantify over arbitrary machines in their fully black-box clause and fix the implementation before PPT machine existence in their semi-black-box clause. Our semi-black-box quantifier order $(\mathcal D,\mathcal R,f)$ matches the BNB order of Baecher, Brzuska and Fischlin~\cite[Def.~2.2]{BBF13}, augmented with per-parameter success and a polynomial primitive-query budget with unrestricted local computation. Uniformity of $\lambda_0$ across implementations is essential in Lemma~\ref{lem:averaged}, as an $f$-dependent threshold $\lambda_0(f)$ could concentrate the expectation over tables on instances with $\lambda_0(f)>\lambda$. Because PPT security alone does not cover the potentially exponential search in Algorithm~\ref{alg:vector}, Section~\ref{sec:oracle-separation} implements it using a fixed language oracle.

\Needspace{18\baselineskip}
\section{A Query Lower Bound over Fields}\label{sec:query}

We work with the random table $O$ of Section~\ref{sec:oracle-model}, allowing setup and both parties to query the table adaptively. Unless stated otherwise, all probabilities in this section are taken over the random table $O$, the setup randomness, and the distinguisher's randomness. For the field bound, take $R=\F_q$ and let $\chi$ be uniform on $X$ of size $m$. Lemmas~\ref{lem:adaptive} and~\ref{lem:elimination} apply to every ring and scalar distribution of Section~\ref{sec:vole}, and only the field test of a nontrivial product equation uses the field assumption.

\Needspace{9\baselineskip}
\begin{theorem}[Query tradeoff for VOLE]\label{thm:main}
For the public batch $I$ of Section~\ref{sec:oracle-model}, there exist a scalar distinguisher $\mathcal D_A$ and a vector distinguisher $\mathcal D_B$, uniform given the algorithms, public parameters, and finite resource bounds, such that their distinguishing advantages $\nu_A,\nu_B$ over a random table and the expected correctness error $\epsilon$ of Definition~\ref{def:marginal} satisfy
\begin{equation}\label{eq:trade}
 T\left(\frac1m+\nu_A+2\epsilon\right)+\nu_B+\frac{2^S}{q^L}+2^{-\lambda}\ge1.
\end{equation}
The scalar distinguisher uses at most $2T$ queries and runs in PPT for efficient honest algorithms and polynomial public bounds. The vector distinguisher makes at most $T_B$ queries during a single receiver evaluation, while its local running time may be exponential.
\end{theorem}

The proof proceeds in three steps. Section~\ref{sec:single-answer} bounds the effect of resampling a single query answer via scalar privacy and correctness. Section~\ref{sec:resampling-unseen} lifts this stability to resampling every entry unseen by setup and the receiver. Section~\ref{sec:vector-privacy} constructs the vector distinguisher to complete the proof of Theorem~\ref{thm:main}.

\subsection{Changing One Answer}\label{sec:single-answer}

We first condition on a setup and receiver transcript $W$ of positive probability before examining the sender's queries, which fixes both seeds, the receiver output, and all answers on $K$, while Lemma~\ref{lem:random-table-transcript} guarantees that the remaining entries follow the independent uniform distribution in Eq.~\eqref{eq:conditional-table}. The next lemma selects a single entry to resample according to its position in the sender's execution.

\Needspace{6\baselineskip}
\begin{lemma}[Adaptive changes with fixed transcripts]\label{lem:adaptive}
Order distinct sender queries by their first occurrence. Fix $j$ or sample it independently of setup and the table. Replace the answer to the $j$th distinct query by an independent uniform answer, leaving the table unchanged if the query is absent or its oracle input lies in $K$. The modified table jointly with $W$ has the original distribution, and the setup and receiver executions are unchanged.
\end{lemma}
\begin{proof}
Fix $W$ and $j$, and condition further on the sender's execution prefix just before its $j$th distinct query, or on the complete execution if that query is absent. If the position is unused or its input lies in $K$, the table is unchanged. Otherwise, the prefix fixes the oracle input $u\notin K$ before receiving its answer. Since $u$ was not queried in $W$ or the prefix, conditioned on the prefix and all entries other than $u$, $O(u)$ remains uniform by Eq.~\eqref{eq:conditional-table}. Resampling $O(u)$ therefore preserves the conditional distribution of both the table and the prefix. Averaging over prefixes, $W$, and $j$ completes the proof, while the entries on $K$ and the setup randomness remain untouched.
\end{proof}

\begin{procedurebox}
\refstepcounter{boxedalgorithm}\label{alg:scalar}
\procedureheading{Algorithm \theboxedalgorithm. Distinguisher $\mathcal D_A$ for scalar privacy}
\emph{Input.} $(s_A,y)$ and the public parameters, including the batch and $T$.
\par\noindent\emph{Oracle access.} $O$.
\begin{proceduresteps}
\item Run $A^O(s_A)$ to obtain the normalized output $(\va,\vb)$ and order the distinct queries by first occurrence. For $T=1$ set $j=1$. Otherwise set $k=\lceil\log T\rceil$ and make up to $\lambda+k$ attempts, in each attempt sampling $k$ independent uniform bits, interpreting them as $j-1$, and stopping if $j\le T$. Reject if all attempts fail or the $j$th distinct query is absent.
\item Run the sender again, replacing the answer to the selected query by an independent uniform answer that is reused at every query to that input in the second run, and using $O$ elsewhere, obtaining normalized $(\va',\vb')$.
\item If $\va'=\va$, reject. Otherwise let $t$ be the first changed coordinate in batch order and accept iff
\[
 y(a'_t-a_t)=b_t-b'_t .
\]
\end{proceduresteps}
\end{procedurebox}

\Needspace{8\baselineskip}
\begin{lemma}[Single-query resampling bound over fields]\label{lem:single-query}
In the setting of Theorem~\ref{thm:main}, sample a uniform position $j^*\in[T]$ independently of setup, evaluations, and the table. Let $E$ be the event that the $j^*$th distinct sender query exists, its oracle input lies outside $K$, and resampling its answer changes the slope vector $\va$. Then the distinguisher $\mathcal D_A$ of Algorithm~\ref{alg:scalar} makes at most $2T$ oracle queries, runs in PPT for efficient honest algorithms and polynomial public bounds, and its distinguishing advantage $\nu_A$ over a random table satisfies
\begin{equation}\label{eq:scalar}
 \Prb[E]\le \frac1m+\nu_A+2\epsilon+\frac{2^{-\lambda}}{T}.
\end{equation}
\end{lemma}
\begin{proof}
Algorithm~\ref{alg:scalar} runs $A^O(s_A)$ twice, making at most $2T$ oracle queries, and its local work is polynomial for efficient honest algorithms and polynomial public bounds. It replaces the selected answer whenever the position exists, even if the input belongs to $K$. Only the auxiliary resampling of Lemma~\ref{lem:adaptive} checks membership in $K$. In the scalar-privacy experiment of Definition~\ref{def:marginal}, we compare Algorithm~\ref{alg:scalar} on $(s_A,x)$ in $\mathsf{Real}^O$ and on $(s_A,Y)$ in $\mathsf{Ideal}^O$, where $Y\in X$ is independent and uniform.

Conditional on obtaining an in-range position, the sampler in Step~1 is uniform on $[T]$, and the event that all attempts fall outside $[T]$ is independent of the table and the original execution. For $T\ge2$, its failure probability satisfies
\[
 p_{\mathrm{fail}}=(1-T/2^k)^{\lambda+k}\le 2^{-\lambda-k}\le 2^{-\lambda}/T,
\]
and $p_{\mathrm{fail}}=0$ when $T=1$, while an unused position triggers a separate rejection.

We first upper-bound the ideal acceptance probability $p_{\mathrm{ideal}}:=\Prb[\mathsf{Ideal}^O_{\mathcal D_A}(1^\lambda)=1]$. When $\va'\ne\va$, the first changed coordinate $t$ has $a'_t-a_t\ne0$, so $y(a'_t-a_t)=b_t-b'_t$ has a unique solution in $\F_q$. Because the two sender runs are independent of $Y$, we obtain $p_{\mathrm{ideal}}\le (1-p_{\mathrm{fail}})/m\le1/m$.

We next lower-bound the real acceptance probability $p_{\mathrm{real}}:=\Prb[\mathsf{Real}^O_{\mathcal D_A}(1^\lambda)=1]$. Consider the auxiliary table of Lemma~\ref{lem:adaptive} at position $j^*$, which keeps the original table if the position is absent or the input belongs to $K$, and let $C$ and $C^*$ be correctness on the original and auxiliary tables. By Lemma~\ref{lem:adaptive}, we have
\[
 \Prb[E\cap(\overline C\cup\overline{C^*})]\le \Prb[\overline C]+\Prb[\overline{C^*}]=2\epsilon ,
\]
which averages over executions and the table without requiring a conditional error bound given $E$. On $E$, Algorithm~\ref{alg:scalar}'s substitution at $j^*$ agrees with the auxiliary change, even though the algorithm does not know $K$, and on $E\cap C\cap C^*$ the unchanged receiver output gives $x(a'_t-a_t)=b_t-b'_t$ at the first changed coordinate. Coupling the sampled position to $j^*$ on success therefore gives $p_{\mathrm{real}}\ge \Prb[E]-2\epsilon-p_{\mathrm{fail}}$. Since $\nu_A=|p_{\mathrm{real}}-p_{\mathrm{ideal}}|\ge p_{\mathrm{real}}-p_{\mathrm{ideal}}$ and $p_{\mathrm{fail}}\le 2^{-\lambda}/T$, we obtain
\[
 \Prb[E]-2\epsilon-\frac{2^{-\lambda}}{T}-\frac{1}{m}\le p_{\mathrm{real}}-p_{\mathrm{ideal}}\le \nu_A,
\]
and rearranging gives Eq.~\eqref{eq:scalar}.
\end{proof}

\Needspace{12\baselineskip}
\subsection{Resampling All Unseen Entries}\label{sec:resampling-unseen}

We now compare slopes through an arbitrary map fixed before resampling. The field proof takes the identity map, while Section~\ref{sec:extract} takes a quotient determined by an independent list. After conditioning, the disagreement bound also follows from O'Donnell, Saks, Schramm and Servedio~\cite{OSSS05} with the discrete metric and a decision tree reading every coordinate, and~\cite{BBLM05} gives a related variance inequality. We give the direct argument because it drives the query-counting step.

\begin{lemma}[Conditional resampling bound]\label{lem:elimination}
Let $\xi$ be auxiliary data conditionally independent of the table outside $K$ given $W$, and for each realization of $(W,\xi)$ fix a map $\pi=\pi_{W,\xi}$ on $R^L$. Form $O^*$ by keeping the entries on $K$ and independently resampling all others with fresh randomness, and let $\va^*$ be the slope output of $A^{O^*}(s_A)$. Independently sample a uniform position in $[T]$, and let $E_\pi$ be the event that the corresponding distinct query exists, its input is outside $K$, and resampling just that answer changes $\pi(\va)$. For every $(W,\xi)$ of positive probability,
\[
 \Prb[\pi(\va)\ne\pi(\va^*)\mid W,\xi]\le T\Prb[E_\pi\mid W,\xi].
\]
\end{lemma}
\begin{proof}
Given a fixed $(W,\xi)$, we take all probabilities below under this conditioning. By conditional independence, Eq.~\eqref{eq:conditional-table} still holds. Let $\va(O')$ be the slope on $O'$ with seed $s_A$, and let $O_u$ be the table obtained from $O$ by independently resampling only the entry at input $u$.

To interpolate between $O$ and $O^*$, we order the entire universe $\mathcal U=\{u_1,\ldots,u_{|\mathcal U|}\}$ independently of the execution and sample an independent table $\widetilde O$. For $0\le h\le|\mathcal U|$, let $O^{(h)}$ use $\widetilde O(u_i)$ at inputs with $i\le h$ and $u_i\notin K$, and $O(u_i)$ elsewhere, and set $\va^{(h)}=\va(O^{(h)})$. The endpoints are coupled as $(\va,\va^*)$, and each intermediate table has the same conditional distribution as $O$. If $u_h\in K$, then $O^{(h-1)}=O^{(h)}$. Otherwise, the new answer is independent of $O^{(h-1)}$, so $(O^{(h-1)},O^{(h)})$ has the same conditional distribution as $(O,O_{u_h})$. Using the same map $\pi$ at every step gives
\begin{equation}\label{eq:hybrid-sum}
\begin{aligned}
 \Prb[\pi(\va)\ne\pi(\va^*)]
 &\le \sum_{h=1}^{|\mathcal U|}\Prb[\pi(\va^{(h-1)})\ne\pi(\va^{(h)})]\\
 &=\sum_{u\in\mathcal U\setminus K}\Prb[\pi(\va(O))\ne\pi(\va(O_u))].
\end{aligned}
\end{equation}
This equality uses only the distribution of each adjacent pair, even though the sender may follow different adaptive query paths on intermediate tables.

Now condition further on $O$ in the final sum of Eq.~\eqref{eq:hybrid-sum}. If $A^O(s_A)$ never queries $u$, changing the answer at $u$ leaves its entire execution unchanged, so each contributing input occurs at exactly one of the at most $T$ first occurrences. A uniform position in $[T]$ selects each such input with probability $1/T$, making the conditional sum equal to $T \cdot \Prb[E_\pi\mid W,\xi,O]$. Averaging over $O$ completes the proof.
\end{proof}

Taking $\xi$ constant and $\pi$ the identity, averaging over $W$, and applying Lemma~\ref{lem:single-query} gives the field bound
\[
 \Prb[\va\ne\va^*]\le T\Prb[E]\le T\left(\frac1m+\nu_A+2\epsilon\right)+2^{-\lambda}.
\]

\subsection{A Distinguisher for Vector Privacy}\label{sec:vector-privacy}

\begin{procedurebox}
\refstepcounter{boxedalgorithm}\label{alg:vector}
\procedureheading{Algorithm \theboxedalgorithm. Distinguisher $\mathcal D_B$ for vector privacy}
\emph{Input.} $(s_B,\mathbf y)$ and the public parameters, including the batch and the bounds $S,T$.
\par\noindent\emph{Oracle access.} $O$ for the receiver evaluation in Step~1.
\begin{proceduresteps}
\item Run $B^O(s_B)$ to obtain the receiver outputs and the table $V_B$.
\item Sample a sequence $\tau$ of $T$ independent uniform random blocks of the public maximum answer length.
\item Enumerate the $S$-bit encodings of candidate pairs $(s,V)$, discarding malformed encodings and tables with inconsistent answers or conflicts with $V_B$. For each remaining candidate, simulate $A(s)$ with $V\cup V_B$ as the known entries, reading sequential prefixes from $\tau$ for new inputs outside this table, caching replies on repeated queries, and resetting both $\tau$ and the cache for each candidate. Enforce the public resource bounds and normalize the simulated output.
\item Let $\mathcal V$ be the set of distinct first components of the retained simulation outputs. Accept iff $\mathbf y\in\mathcal V$.
\end{proceduresteps}
\end{procedurebox}

\begin{proof}[Proof of Theorem~\ref{thm:main}]
Let $\mathcal D_A$ and $\mathcal D_B$ be Algorithms~\ref{alg:scalar} and~\ref{alg:vector}, respectively. Lemma~\ref{lem:single-query} establishes the query and runtime bounds for $\mathcal D_A$ together with Eq.~\eqref{eq:scalar}, while Algorithm~\ref{alg:vector} queries $O$ only during its single receiver evaluation in Step~1, making at most $T_B$ queries.

To analyze $\mathcal D_B$, let $\mathcal V(V_B,\tau)$ denote the set produced in Algorithm~\ref{alg:vector}, suppressing the fixed batch $I$, algorithms, and public bounds $S,T$, where the first argument supplies the known answers. Given these answers and the random blocks $\tau$, the search is deterministic, makes no calls to $O$, and may examine all $2^S$ encodings. Because each consistent candidate starts with its own cache and reads the same sequence $\tau$ from the beginning, different simulations need not be independent.

We first bound the acceptance probability in the ideal vector-privacy experiment of Definition~\ref{def:marginal}. Let $p_{\mathrm{real}}:=\Prb[\mathsf{Real}^O_{\mathcal D_B}(1^\lambda)=1]$ and $p_{\mathrm{ideal}}:=\Prb[\mathsf{Ideal}^O_{\mathcal D_B}(1^\lambda)=1]$ denote the acceptance probabilities of Algorithm~\ref{alg:vector} on $(s_B,\va)$ and $(s_B,\mathbf U)$, respectively, over the random table $O$. The local simulation adapts the approach of Hajiabadi et al.~\cite{HLOW24}. In the ideal experiment, $\mathbf U$ remains uniform on $\F_q^L$ given $(s_B,V_B,\tau)$, so $p_{\mathrm{ideal}}=\E_{s_B,V_B,\tau}[|\mathcal V|/q^L]\le 2^S/q^L$.

Turning to the real experiment, fix $(W,O)$. The true pair $(s_A,V_G)$ is among the retained candidates, and its simulation starts with the answers on $K$ and uses independent blocks of $\tau$ outside $K$, producing the conditional distribution of $\va^*$ regardless of how other candidates use $\tau$. Coupling this single simulation to $\va^*$ and applying Lemma~\ref{lem:elimination} with constant $\xi$ and $\pi$ the identity, together with Eq.~\eqref{eq:scalar}, gives
\[
 p_{\mathrm{real}}=\Prb[\va\in\mathcal V]\ge\Prb[\va=\va^*]\ge 1-T\left(\frac1m+\nu_A+2\epsilon\right)-2^{-\lambda}.
\]
Since $\nu_B=|p_{\mathrm{real}}-p_{\mathrm{ideal}}|\ge p_{\mathrm{real}}-p_{\mathrm{ideal}}$, combining the bounds on $p_{\mathrm{real}}$ and $p_{\mathrm{ideal}}$ proves Eq.~\eqref{eq:trade}.
\end{proof}

Whenever $L\log q\ge S+1$, $m\ge 8T$, and $\lambda\ge 3$, we have $2^S/q^L\le 1/2$, $T/m\le 1/8$, and $2^{-\lambda}\le 1/8$, so Eq.~\eqref{eq:trade} gives
\begin{equation}\label{eq:threshold-max}
 \max\{\nu_A,\nu_B,\epsilon\}\ge \eta(\lambda):=\frac{1}{4(3T+1)}.
\end{equation}

\section{From Random Tables to Black-Box Separations}\label{sec:separation}

Theorem~\ref{thm:main} bounds correctness and privacy over random implementations using query counts rather than running time. Because a security reduction must succeed at each fixed implementation, we first bound inversion probabilities and distinguishing advantages on random tables, and then show that the distinguishing advantage over a random table of any admissible PCF distinguisher must be negligible. This transfer applies equally to the ring characterization in Section~\ref{sec:lists}.

\Needspace{8\baselineskip}
\subsection{Primitive Interfaces and Random Tables}\label{sec:primitives}

We instantiate the standalone challenges of Definitions~\ref{def:owf}--\ref{def:prf} at primitive length $n$ in place of their security parameter, together with oracle access to the primitive implementation $O$. When analyzing a PCF reduction, its outer security parameter $\lambda$ is fixed additional public input, so the reduction receives both $1^\lambda$ and $1^n$. Here the adversary may make polynomially many queries with unrestricted local computation. For each primitive, we sample the table $O$ independently across lengths $n\ge1$ and distinct inputs, with uniform answers of the specified lengths:
\begin{itemize}
\item \emph{OWFs.} Use the length-preserving interface. Querying the implementation at $(n,u)$ returns $O_n(u)\in\{0,1\}^n$ for $u\in\{0,1\}^n$.
\item \emph{Doubling PRGs.} Querying the implementation at $(n,s)$ returns $G_n(s)$ for an explicit seed $s$.
\item \emph{PRFs.} Querying the implementation at $(n,k,u)$ returns $F_{n,k}(u)$ for an explicit key $k$, whereas the challenge oracle takes only $u$. Entries for a single length and key form a row, a convention that also permits other public polynomial input and output lengths.
\end{itemize}
Real challenges use the same table, keeping the OWF input, PRG seed, or PRF key hidden. Ideal PRG and PRF challenges are independent of the table. All programs, advice, and resource bounds are fixed before sampling $O$.

\begin{lemma}[Inverting a random function]\label{lem:invert}
Let $O_n:\{0,1\}^n\to\{0,1\}^n$ be uniform and $z$ be independent and uniform on $\{0,1\}^n$. Any adversary fixed independently of $O_n$ that receives $v=O_n(z)$ and makes at most $Q\ge0$ queries finds a preimage of $v$ with probability at most $2(Q+1)2^{-n}$, even with unrestricted local computation.
\end{lemma}
\begin{proof}
Sample independent uniform $z,v\in\{0,1\}^n$ and an independent random function $O'$ at length $n$, fixing the tables at all other lengths and sharing the adversary's randomness across two hybrids. Each hybrid runs the adversary on $v$ and returns $1$ if and only if the output is an $n$-bit preimage of $v$ under the table used in that run: Hybrid~$\mathsf H_0$ uses $O'$ modified at $z$ to return $v$, which gives the real inversion experiment, whereas Hybrid~$\mathsf H_1$ uses the unmodified $O'$. Under $\mathsf H_1$, the at most $Q$ queries and final proposed preimage are independent of $z$, so they include $z$ with probability at most $(Q+1)2^{-n}$, and by lazy sampling any of them maps to $v$ under $O'$ with probability at most $(Q+1)2^{-n}$. Outside these two events, both executions agree through verification and $\mathsf H_0$ fails. For a related bound, see~\cite{DLMM11}.
\end{proof}

For the PRG and PRF comparisons, fix a distinguisher and a primitive length $n$, including any outer security parameter as fixed public input, and let $p_0(f)$ and $p_1(f)$ be its real and ideal acceptance probabilities in the above challenges with oracle access to the fixed table $f$, over the challenge and the distinguisher's randomness.

\begin{lemma}[Random PRG and PRF tables]\label{lem:hidden-row}
Fix any distinguisher with unrestricted local computation and at most $Q'$ queries to the primitive implementation, receiving one PRG challenge or adaptive access to the PRF challenge oracle. At length $n$, $\left|\E_f[p_0(f)-p_1(f)]\right|\le Q'2^{-n}$, where $Q'$ counts evaluations with a supplied seed or key and excludes challenge-oracle queries.
\end{lemma}
\begin{proof}
Sample the table $O$, a uniform row index $w\in\{0,1\}^n$ representing a seed $s$ or key $k$, and an independent uniform row $Z$ consisting of a $2n$-bit string or a random function. Hybrid~$\mathsf H_0$ replaces row $w$ at length $n$ in $O$ by $Z$, whereas $\mathsf H_1$ leaves $O$ unchanged. Both supply $Z$ as the PRG string or PRF challenge oracle and return the distinguisher's output bit, realizing the real and ideal experiments averaged over the table. With shared randomness and challenge replies, the two executions agree until a query to the implementation accesses row $w$ at length $n$. In $\mathsf H_1$, the set $J$ of queried row indices at length $n$ is independent of $w$, so $\Prb[w\in J\mid J]=|J|2^{-n}\le Q'2^{-n}$, which bounds $|\E_f[p_0(f)-p_1(f)]|$.
\end{proof}

Because $p_0(f)-p_1(f)$ can be positive for some tables $f$ and negative for others, averaging it directly over $f$ can lead to cancellation. To avoid this, we bound $\E_f[(p_0(f)-p_1(f))^2]$ using the two-execution technique of~\cite{BDK+11} and~\cite{DY13}.

\begin{lemma}[Second moment of the distinguishing advantage]\label{lem:squared-gap}
Fix a distinguisher $\mathcal D$ for either interface making at most $Q$ implementation and challenge queries in total on every input and reply sequence, counting receipt of a PRG challenge as one request. Then
\begin{equation}\label{eq:squared-gap}
 \E_f[(p_0(f)-p_1(f))^2]\le \frac{2Q}{2^n}.
\end{equation}
\end{lemma}
\begin{proof}
We build a combined distinguisher that runs $\mathcal D$ on the supplied challenge, and then runs a fresh copy of $\mathcal D$ on a real challenge, simulated via the implementation oracle at a fresh uniform seed or key, if the first copy accepts, or on an independent uniform challenge, lazily sampled for a PRF, if it rejects, outputting the second bit.

Fix $f$ and abbreviate $p_0=p_0(f)$ and $p_1=p_1(f)$. The combined distinguisher's real and ideal acceptance probabilities are $p_0^2+(1-p_0)p_1$ and $p_1p_0+(1-p_1)p_1$, whose difference is $(p_0-p_1)^2$. The first copy makes at most $Q$ implementation queries, and the second makes at most $Q$ implementation queries even including those simulating its challenge, by the total query bound. Applying Lemma~\ref{lem:hidden-row} with $Q'=2Q$ therefore gives Eq.~\eqref{eq:squared-gap}.
\end{proof}

\subsection{Security Reduction on Random Implementations}

\begin{lemma}[Distinguishing advantages over a random table]\label{lem:averaged}
Suppose a PCF admits the semi-black-box or fully black-box reduction of Section~\ref{sec:reduction-convention} from one of the three primitives, with table sampled as in Section~\ref{sec:primitives}. Then every admissible distinguisher $\mathcal D$ fixed independently of the table has negligible distinguishing advantage $|\E_f[\Delta_{\mathcal D}(f)]|$ over a random table in Experiment~\ref{exp:vole-pcf}. In particular, this holds for the scalar-privacy and vector-privacy distinguishers and for the expected correctness error of Definition~\ref{def:marginal} on any efficiently specified polynomial-size batch.
\end{lemma}
\begin{proof}
Suppose for contradiction that some admissible distinguisher $\mathcal D$, fixed independently of the table, satisfies $|\E_f[\Delta_{\mathcal D}(f)]|\ge 2\delta(\lambda)$ infinitely often for an efficiently specified inverse polynomial $\delta$, where $\Delta_{\mathcal D}(f)=\Prb[\mathsf{Real}^f_{\mathcal D}(1^\lambda)=1]-\Prb[\mathsf{Ideal}^f_{\mathcal D}(1^\lambda)=1]$ as in Definition~\ref{def:vole-pcf}. For $(\delta,Q_I,\mathcal D)$, fix the semi-black-box reduction $\mathcal R$, its set of allowed challenge lengths, success bound $\beta$, starting parameter $\lambda_0$, and resource bounds $\mathcal B$ before sampling the table. A fully black-box reduction already works for every such $\mathcal D$ at fixed $(\delta,Q_I)$.

Let $Q_R$ bound the reduction's own queries, including challenge requests, and let $C_R$ bound its calls to $\mathcal D$. If $Q_D(\lambda)$ bounds $\mathcal D$'s queries per call across all admissible messages, then the joint query count is at most $Q_R+C_R Q_D$, and we fix a polynomial upper bound $Q\ge1$ on this total independently of $f$. For each $\lambda$, we choose a finite universe containing all inputs reachable in setup and evaluation, by $\mathcal D$ and $\mathcal R$, and by the challenge interfaces at every allowed length, noting that extending a random table preserves its joint distribution on existing inputs.

Next, for every $\lambda\ge\lambda_0$ on the chosen infinite subsequence, $2\delta\le \E_f|\Delta_{\mathcal D}(f)|\le\delta+\Prb_f[|\Delta_{\mathcal D}(f)|\ge\delta]$, so $|\Delta_{\mathcal D}(f)|\ge\delta$ holds with probability at least $\delta$.

Now index by $i$ the choices of length in $\mathcal N_\lambda$ and, for distinguishing, whether to negate the output bit, whose number $N_\lambda$ is polynomial in $\lambda$. For choice $i$ at $f$, let $s_i(f)$ be the reduction's OWF inversion probability or $d_i(f)=p_0(f)-p_1(f)$ its real minus ideal PRG or PRF acceptance probability under Section~\ref{sec:primitives}. On each table in the preceding set, some choice $i$, which may depend on $f$ and $\mathcal D$, satisfies $s_i(f)\ge\beta$ for an OWF, or $d_i(f)^2\ge\beta^2$ for a PRG or PRF. Summing these nonnegative quantities over all choices at each $f$ and then averaging gives
\[
\begin{aligned}
 \delta\beta&\le\sum_i \E_f s_i(f)\le 2N_\lambda(Q+1)2^{-\lambda^c} &&\text{(OWF)},\\
 \delta\beta^2&\le\sum_i \E_f d_i(f)^2\le 2N_\lambda Q\,2^{-\lambda^c} &&\text{(PRG or PRF)}
\end{aligned}
\]
by Lemmas~\ref{lem:invert} and~\ref{lem:squared-gap}, since every allowed length is at least $\lambda^c$. The right-hand sides are negligible, contradicting the inverse-polynomial lower bounds along the chosen subsequence. The final claim follows directly from Definition~\ref{def:marginal}.
\end{proof}

\Needspace{8\baselineskip}
\begin{corollary}[Separation for VOLE-PCFs over fields]\label{cor:bb}
Let $x$ be uniform on a public set $X\subseteq\F_q$ of size $m\ge2$, where the field family and scalar sets are specified uniformly in polynomial time independently of the oracle and satisfy the encoding, sampling, and index enumeration conditions of Section~\ref{sec:vole}. If $m$ has no eventual polynomial bound, no uniform PPT VOLE-PCF whose setup is independent of batch length and whose evaluation supports any polynomial number of distinct indices exists from OWFs, doubling PRGs, or PRFs under the semi-black-box, and hence fully black-box, guarantee of Section~\ref{sec:reduction-convention}.
\end{corollary}
\begin{proof}
Suppose a construction and reductions exist. Fix a polynomial $S(\lambda)$ bounding the padded length of $(s_A,V_G)$ independently of the batch and set $L=S(\lambda)+\lambda+1$. Enumeration supplies a batch for all $\lambda\ge\lambda_L$, with $2^S/q^L\le 2^{-\lambda-1}$ and distinguishers outputting~$0$ below $\lambda_L$. Letting $T,T_B$ be polynomial query bounds on this batch, infinitely many $\lambda\ge\max\{\lambda_L,3\}$ satisfy $m\ge 8T$. At every such $\lambda$, Eq.~\eqref{eq:threshold-max} bounds at least one of $\nu_A,\nu_B,\epsilon$ from below by $\eta(\lambda)=\frac{1}{4(3T+1)}$, so by the pigeonhole principle one of the three fixed uniform distinguishers achieves distinguishing advantage at least $\eta(\lambda)$ over a random table infinitely often, contradicting Lemma~\ref{lem:averaged}.
\end{proof}

We next apply the fixed-length PCG interface of Section~\ref{sec:pcf-security}.

\begin{corollary}[A sufficient encoding bound for excluding VOLE-PCGs]\label{cor:pcg-boundary}
Let $x$ be uniform on a public set $X\subseteq\F_q$ of size $m\ge2$ satisfying the field, encoding, and sampling conditions of Corollary~\ref{cor:bb}. Fix a uniformly computable batch $I$ of $L(\lambda)$ distinct indices of polynomial total length, and consider a VOLE-PCG for this batch whose setup may depend on $I$, such that $(s_A,V_G)$ admits a public, injective, efficiently decodable padded encoding of $S(\lambda)\le L(\lambda)\log q-1$ bits for all sufficiently large $\lambda$. If $m$ has no eventual polynomial bound, no uniform PPT construction of such a PCG exists from OWFs, doubling PRGs, or PRFs under either guarantee of Section~\ref{sec:reduction-convention}.
\end{corollary}
\begin{proof}
Theorem~\ref{thm:main} permits $G$ to depend on $I$, and the distinguishers compute this single public batch locally without querying the primitive, requiring no arbitrary-batch enumeration. Each call uses one batch reply under Section~\ref{sec:pcf-security}, so the proof of Lemma~\ref{lem:averaged} applies unchanged. Moreover, $S\le L\log q-1$ gives $2^S/q^L\le 1/2$, so Eq.~\eqref{eq:threshold-max} holds whenever $m\ge 8T$ and $\lambda\ge 3$, and Lemma~\ref{lem:averaged} gives the same contradiction.
\end{proof}

Corollary~\ref{cor:pcg-boundary} makes no claim for $S>L\log q-1$. Moreover, in both corollaries, uniformity on $X$ is what gives the $1/m$ bound on an independent scalar guess. Over arbitrary distributions or general rings, a large support alone gives no such bound, motivating the ring characterization in Section~\ref{sec:lists}.

\section{A Characterization by Product Predictions}\label{sec:lists}

Over a field, $xg=z$ determines the scalar uniquely whenever $g\ne0$. Over a ring, many scalars can solve $xg=z$, so we retain the product equation and ask which slope differences the matching equations generate. Let $R$ and $\chi$ be as in Section~\ref{sec:vole}.

\Needspace{7\baselineskip}
A \emph{prediction list} $\mathcal L$ is a finite sequence of pairs $(g,z)\in R^2$, counting repetitions in $|\mathcal L|$. When only coverage matters, we identify $\mathcal L$ with its underlying set, since duplicates leave the generated subgroup unchanged. For $y\in R$ define
\[
 H_y(\mathcal L)=\langle g:(g,z)\in\mathcal L,\ yg=z\rangle_+ .
\]
We say that $\mathcal L$ \emph{covers} $y$ if $H_y(\mathcal L)=R$. Multiple predictions for the same $g$ are allowed.

\begin{theorem}[Predicting products of the VOLE scalar]\label{thm:lists}
Assume the representation, sampling, and index conditions of Section~\ref{sec:vole}. In either the fully black-box or semi-black-box model of Section~\ref{sec:reduction-convention}, an efficient VOLE-PCF from PRFs secure under Definition~\ref{def:vole-pcf} exists if and only if a uniform PPT algorithm without oracle access outputs a polynomial-size list $\mathcal L$ of pairs in $R^2$ such that, for $x\sim\chi$ sampled independently of $\mathcal L$,
\[
 \Prb[H_x(\mathcal L)\ne R] \le \negl(\lambda),
\]
where the probability is over the generator and the independent scalar sample. Necessity holds also for OWFs and length-doubling PRGs, even under semi-black-box reductions, whereas sufficiency achieves the stronger fully black-box guarantee. Of the index assumptions, necessity uses only enumeration and public polynomial bounds on the lengths of indices in each batch.
\end{theorem}

Sufficiency uses a single reduction for all admissible distinguishers at fixed advantage and request bounds, whereas necessity permits the reduction to depend on the distinguisher while still preceding the implementation. We prove sufficiency in Section~\ref{sec:construct} and necessity in Section~\ref{sec:extract}. Section~\ref{sec:oracle-separation} separately treats uniform PPT security relative to a common oracle, where the necessary lists may be nonuniform.

\subsection{Constructing a PCF from Predictions}\label{sec:construct}

Let $D_{\max}\ge1$ be a public polynomial bound on $|\mathcal L|$. Each occurrence of $(g,z)\in\mathcal L$ defines a slope row $(g,z)$ and an auxiliary row $(0,g)$, and Construction~\ref{con:list} assigns independent PRF keys by occurrence and row type even when two rows share the same pair of entries. The slope row contributes 0 to the receiver when $xg=z$, whereas the auxiliary rows supply an independent intercept mask when neither party is corrupted.

\begin{procedurebox}
\refstepcounter{boxedconstruction}\label{con:list}
\procedureheading{Construction \theboxedconstruction. VOLE from a prediction list and a PRF}
Let $F_{n,k}$ be a PRF with key, input, and output length $n=(\lambda+1)^d$ for a fixed integer $d\ge1$ such that $n\ge\max\{\ell_I,b_R+\lambda\}$.
\begin{proceduresteps}
\item Generate $\mathcal L$ and independently sample $x$ using the bounded sampler for $\chi$, defaulting to $0$ on failure. For each occurrence of $(g,z)\in\mathcal L$, create a slope row $(g,z)$ and an auxiliary row $(0,g)$, labeling each row with its occurrence index and type, slope or auxiliary, and assigning an independent uniform PRF key.
\item Include $\mathcal L$ in both seeds. Give the sender all labeled keys, and give the receiver $x$ together with all labeled keys except those of slope rows with $xg=z$, so that both parties can match each retained key to its row $(u,v)$ via $\mathcal L$.
\item At a public index, each party evaluates its available keys on the padded injective index encoding. For row $(u,v)$, read the first $b_R+\lambda$ bits as an unsigned integer $r$, add $(ru,-rv)$ to the sender pair, and add $r(xu-v)$ to the receiver entry. Each party sums over its own rows, and the receiver also outputs $x$.
\end{proceduresteps}
\end{procedurebox}

\begin{proof}[Proof of Theorem~\ref{thm:lists}, sufficiency]
Integer multiples $ru$ are computed by doubling and addition in $(R,+)$, so $x(ru)=r(xu)$ holds even in noncommutative rings. Every omitted row satisfies $xu=v$, establishing the VOLE identity at every implementation even on a sampler failure. If the default scalar lies outside the support of $\chi$, the statistical comparison below accounts for that event in full.

To prove security, fix a PRF implementation $f$, an admissible distinguisher $\mathcal D$, and a bound $Q_I$ on index requests. In every hybrid defined below, $\mathcal D$ first selects its corruption mode $b\in\{\mathsf{none},\mathsf{send},\mathsf{recv}\}$ with oracle access to $f$, and setup samples $\mathcal L$, $x$, and all keys as in Construction~\ref{con:list}. Reserve $M=2D_{\max}$ row positions, two per possible list occurrence, treating absent rows as inactive. Which positions are \emph{designated} for replacement by independent random functions depends on $b$: none if $b=\mathsf{send}$, the omitted matching slope rows if $b=\mathsf{recv}$, and both matching slope rows and all auxiliary rows if $b=\mathsf{none}$.

Hybrid $\mathsf H_j$ for $0\le j\le M$ replaces the designated rows among positions $1,\ldots,j$ by independent random functions, caching replies on repeated requests, while evaluating all other present rows via their PRF keys. Each hybrid returns $\mathcal D$'s bit. Thus $\mathsf H_0$ is $\mathsf{Real}^f_{\mathcal D}(1^\lambda)$ of Experiment~\ref{exp:vole-pcf}, and $\mathsf H_{j-1}$ and $\mathsf H_j$ coincide whenever position $j$ is absent or undesignated. Consider the three cases in $\mathsf H_M$:
\begin{itemize}
\item \emph{Sender corruption.} The list and sender keys are independent of $x$, and correctness fixes the receiver's replies once the sender's outputs and $x$ are fixed. Only bounded sampling of $x$ enters the comparison.
\item \emph{Receiver corruption.} Fix the receiver seed with scalar $x$. Each omitted row contributes $(rg,-x(rg))$. If $g$ has additive order $d_g\le 2^{b_R}$, reducing a uniform $(b_R+\lambda)$-bit integer modulo $d_g$ has statistical distance at most $d_g2^{-b_R-\lambda}\le 2^{-\lambda}$ from uniform by Section~\ref{sec:primitive-security}. Coupling these coefficients to independent uniform residues, their multiples sum to a uniform element of $H_x(\mathcal L)$ by equal fiber sizes of the addition map. Under coverage, the slope at each new index is uniform on $R$ given $f$, $s_B$, prior replies, and $(x,c)$, with $b=c-xa$.
\item \emph{No corruption.} Under coverage, the matching elements $g$ generate $(R,+)$, so the elements $g$ in the auxiliary rows $(0,g)$ do as well. After the same residue coupling, the replaced matching slope rows contribute $(U_0,-xU_0)$ to the sender and $0$ to the receiver, while the replaced auxiliary rows contribute $(0,U_1)$ to the sender and $U_1$ to the receiver for independent uniform $U_0,U_1\in R$. Together the replacement rows contribute
\[
 (U_0,-xU_0)+(0,U_1)=(U_0,-xU_0+U_1),
\]
which is uniform on $R^2$ and shifts any remaining non-matching rows $(a_0,b_0)$ to a uniform pair $(a,b)\in R^2$ with receiver entry $c=xa+b$.
\end{itemize}
By injectivity of the index encoding, replaced rows use independent uniform values at each new index, extending the coupling across adaptive requests with cached replies on repeated requests. Let $\gamma$ sum the non-coverage probability for an independent exact scalar and the sampler failure probability. Under receiver corruption, the ideal experiment retains the real seed $s_B$, whose scalar fails coverage with probability at most $\gamma$ without conditioning on coverage. In the other two cases, coupling the bounded-sampler output to an exact sample accounts for both sampler failure and non-coverage under the exact distribution. With at most $M$ residue couplings per new index, we obtain
\[
 \left|\Prb[\mathsf H_M=1]-\Prb[\mathsf{Ideal}^f_{\mathcal D}(1^\lambda)=1]\right|
 \le \gamma+M Q_I2^{-\lambda},
\]
independently of $f$ and of the distinguisher subject to the request bound.

We now embed a single PRF challenge into the hybrid sequence via Reduction~\ref{red:prf}.

\begin{procedurebox}
\refstepcounter{boxedreduction}\label{red:prf}
\procedureheading{Reduction \theboxedreduction. Embedding one PRF challenge}
\begin{proceduresteps}
\item Run $\mathcal D$ up to its corruption choice $b$ with oracle access to $f$, and generate $\mathcal L$ and $x$ as in Construction~\ref{con:list}. Sample $j$ uniformly from $\{1,\ldots,2^{\lceil\log M\rceil}\}$. If $j>M$ or row $j$ is not designated for replacement, output an independent uniform bit and halt.
\item Use the challenge oracle for row $j$ and independent cached random functions for earlier designated rows, generate fresh keys for all other present rows, and supply the exposed seed, if any.
\item Answer adaptive index requests via Construction~\ref{con:list} and output $\mathcal D$'s bit.
\end{proceduresteps}
\end{procedurebox}

For designated $j$, the distinguisher receives no key for row $j$ or any earlier designated row. In the PRF experiment of Definition~\ref{def:prf} instantiated at length $n=(\lambda+1)^d$ with oracle access to $f$ as in Section~\ref{sec:primitives}, Reduction~\ref{red:prf} thus simulates $\mathsf H_{j-1}$ with $F_{n,k}$ and $\mathsf H_j$ with $\mathsf{RF}$. All other choices of $j$ contribute zero difference, including every choice under sender corruption. Averaging over the corruption choice and setup samples before the independent choice of $j$, each $j\in[M]$ is selected with probability $p_{\mathrm{sel}}/M$ where $p_{\mathrm{sel}}=M/2^{\lceil\log M\rceil}>1/2$. Whenever $|\Delta_{\mathcal D}(f)|\ge\delta$, for all sufficiently large $\lambda$, uniformly in $f$ and $\mathcal D$, we have $\gamma+M Q_I2^{-\lambda}\le\delta/2$. Combining the differences gives reduction distinguishing advantage at least
\[
 \frac{p_{\mathrm{sel}}}{M}\left|\Prb[\mathsf H_0=1]-\Prb[\mathsf H_M=1]\right|
 \ge \frac{\delta}{4M}=\frac{\delta}{8D_{\max}}.
\]
Because the fixed exponent $d$ is independent of $Q_I$ and $\mathcal N_\lambda=\{(\lambda+1)^d\}\subseteq[\lambda,\lambda^{2d}]$ for $\lambda\ge2$, the common request-length bound and efficient index map establish the fully black-box guarantee of Section~\ref{sec:reduction-convention}.
\end{proof}

\subsection{Extracting Predictions from a PCF}\label{sec:extract}

\begin{proof}[Proof of Theorem~\ref{thm:lists}, necessity]
It suffices to assume the semi-black-box guarantee of Section~\ref{sec:reduction-convention}, which every fully black-box construction also satisfies. Fix an efficient candidate and a padded encoding of $(s_A,V_G)$ of length $S$, take $L=S+\lambda+1$, enumerate the public batch as in Section~\ref{sec:vole}, and fix a polynomial bound $T\ge1$ on distinct sender queries on this batch. Below the enumeration threshold, the generator returns the empty list and the tests output~$0$. In the extraction argument below, the local list trials use fresh, lazily sampled tables independent of the real oracle, whereas the fixed-round tests and combined distinguishers run in Experiment~\ref{exp:vole-pcf} over the random table $O$.

We construct the oracle-free list generator by running $N=2\lambda b_R T$ independent local trials, each simulating setup and Steps~1--2 of Algorithm~\ref{alg:scalar} on a fresh, lazily sampled table. If the bounded position sampler fails, which occurs with probability $p_{\mathrm{fail}}\le 2^{-\lambda}/T$, or if the selected position is unused, the trial returns the empty list. Otherwise, it records all $L$ pairs $(g_v,z_v)=(a'_v-a_v,b_v-b'_v)$ for $v\in[L]$ without testing which pairs match. As in Algorithm~\ref{alg:scalar}, this substitution never checks membership in $K$. Let $\mathcal L_j$ concatenate the first $j$ trials, starting from $\mathcal L_0=\emptyset$. The generator outputs $\mathcal L_N$ in uniform PPT without oracle calls or subgroup tests, and while repetitions count toward the length bound $|\mathcal L_j|\le jL$, they do not affect $H_y(\mathcal L_j)$.

To analyze the non-coverage probability of $\mathcal L_N$ for an independent sample $Y\sim\chi$, consider a fresh execution over the random table $O$, independently of $\mathcal L_j$, with real receiver scalar $x$ and independent $Y\sim\chi$. For $0\le j\le N$, set
\[
 p_j=\Prb[H_Y(\mathcal L_j)\ne R],\qquad
 r_j=\Prb[H_x(\mathcal L_j)\ne R],\qquad
 \Phi_j=\E\log[R:H_Y(\mathcal L_j)].
\]
Because $|R|\le2^{b_R}$, the logarithm vanishes under coverage and otherwise lies between $1$ and $b_R$, so $p_j\le\Phi_j\le b_R p_j$. For the same $Y$, extending the list by one more trial never increases this logarithm and decreases it by at least~$1$ whenever the subgroup grows strictly.

We relate the decrease in $\Phi_j$ across rounds to three fixed-round distinguishers. Fix $0\le j<N$. For each $i\in\{\mathrm{cov},\mathrm{grow},\mathrm{proj}\}$, the round-$j$ distinguisher $\mathcal D_{i,j}$ samples $\mathcal L_j$ locally and independently of Experiment~\ref{exp:vole-pcf}, then executes one of the batch specializations of Definition~\ref{def:marginal}. Let
\[
 \Delta_{i,j}:=\E_O[\Delta_{\mathcal D_{i,j}}(O)]
 =\Prb[\mathsf{Real}^O_{\mathcal D_{i,j}}(1^\lambda)=1]-\Prb[\mathsf{Ideal}^O_{\mathcal D_{i,j}}(1^\lambda)=1]
\]
denote its acceptance-probability difference over the random table, the list, and the experiment randomness. The query counts below refer to each distinguisher's own queries beyond requesting the batch $I$, while local computation, including subgroup checks, may be unbounded:
\begin{itemize}
\item \emph{Coverage ($\mathrm{cov}$).} In the scalar-privacy experiment ($b=\mathsf{send}$), the input is $(s_A,y)$ with $y=x$ in $\mathsf{Real}^O$ and $y=Y$ in $\mathsf{Ideal}^O$. The distinguisher accepts iff $H_y(\mathcal L_j)=R$ without using $s_A$ or making any oracle queries, so its real and ideal acceptance probabilities are $1-r_j$ and $1-p_j$, respectively.
\item \emph{Enlargement ($\mathrm{grow}$).} In the scalar-privacy experiment ($b=\mathsf{send}$), given $(s_A,y)$, the distinguisher performs the trial's two sender evaluations using the actual oracle, making at most $2T$ queries, rejects on sampling failure or an unused position, and accepts iff $\exists v\in[L]:\; yg_v=z_v\land g_v\notin H_y(\mathcal L_j)$. In $\mathsf{Ideal}^O$, averaging over setup and the table gives the new pairs the same distribution as the next local trial, independently of $(Y,\mathcal L_j)$, so acceptance implies strict subgroup growth and occurs with probability at most $\Phi_j-\Phi_{j+1}$.
\item \emph{Projected membership ($\mathrm{proj}$).} In the vector-privacy experiment ($b=\mathsf{recv}$), the input is $(s_B,\mathbf y)$ with $\mathbf y=\va$ in $\mathsf{Real}^O$ and $\mathbf y=\mathbf U$ uniform on $R^L$ in $\mathsf{Ideal}^O$. The distinguisher runs $B^O(s_B)$ once, making at most $T_B$ queries, to obtain $x$ and $V_B$, sets $H=H_x(\mathcal L_j)$, rejects if $H=R$, and otherwise samples independent uniform blocks $\tau$ as in Algorithm~\ref{alg:vector} and accepts iff $\exists\mathbf v\in\mathcal V(V_B,\tau):\; \mathbf y-\mathbf v\in H^L$. Given $(s_B,V_B,\mathcal L_j,\tau)$ with $H\ne R$, the ideal challenge $\mathbf U$ projects uniformly onto $[R:H]^L\ge2^L$ vectors, of which at most $2^S$ occur among the candidates, so ideal acceptance is at most $2^{S-L}$.
\end{itemize}
Letting $E_{\mathrm{grow},j}$ and $E_{\mathrm{proj},j}$ denote acceptance by $\mathcal D_{\mathrm{grow},j}$ and $\mathcal D_{\mathrm{proj},j}$ in $\mathsf{Real}^O$, the three comparisons give
\[
 \Delta_{\mathrm{cov},j}=p_j-r_j,\qquad
 \Prb[E_{\mathrm{grow},j}]\le\Phi_j-\Phi_{j+1}+\Delta_{\mathrm{grow},j},\qquad
 \Prb[E_{\mathrm{proj},j}]\le 2^{S-L}+\Delta_{\mathrm{proj},j}.
\]

We next derive a contraction recurrence for $\Phi_j$. Fix $(W,\mathcal L_j)$ and let $\pi$ reduce each coordinate modulo $H=H_x(\mathcal L_j)$. The transcript fixes $x$ and the list is independent of the unseen entries, so Lemma~\ref{lem:elimination} applies with $\xi=\mathcal L_j$. As in Section~\ref{sec:vector-privacy}, couple the simulation for $(s_A,V_G)$ to $\va^*$. If $H\ne R$ and $\pi(\va)=\pi(\va^*)$, then $E_{\mathrm{proj},j}$ occurs, so after averaging over $(W,\mathcal L_j)$ we obtain
\[
 r_j\le \Prb[E_{\mathrm{proj},j}]+T\Prb[E_\pi]\le 2^{S-L}+\Delta_{\mathrm{proj},j}+T\Prb[E_\pi].
\]
On $E_\pi$, resampling an answer outside $K$ produces some $g_v\notin H$. Coupling the exact position to the enlargement distinguisher's bounded sampler when sampling succeeds guarantees that the substitutions agree, so if both executions are correct then the unchanged receiver output satisfies $xg_v=z_v$ by Eq.~\eqref{eq:difference} and $E_{\mathrm{grow},j}$ occurs. By Lemma~\ref{lem:adaptive}, the probability of a correctness error on the original or auxiliary table is at most $2\epsilon$ after averaging, without conditioning on $E_\pi$. Thus,
\[
\begin{aligned}
 T\Prb[E_\pi]
 &\le T\bigl(\Prb[E_{\mathrm{grow},j}]+2\epsilon+p_{\mathrm{fail}}\bigr)\\
 &\le T(\Phi_j-\Phi_{j+1}+\Delta_{\mathrm{grow},j}+2\epsilon)+2^{-\lambda}.
\end{aligned}
\]
Substituting into the bound on $r_j$ and using $\Phi_j/b_R\le p_j=r_j+\Delta_{\mathrm{cov},j}$ gives
\begin{equation}\label{eq:missing}
 \Phi_{j+1}\le\left(1-\frac{1}{b_R T}\right)\Phi_j+\Delta_{\mathrm{grow},j}+2\epsilon
             +\frac{\Delta_{\mathrm{cov},j}+\Delta_{\mathrm{proj},j}+2^{S-L}+2^{-\lambda}}{T}.
\end{equation}

Because $N$ grows with $\lambda$, we combine all $N$ rounds into a single fixed uniform distinguisher for each comparison type $i\in\{\mathrm{cov},\mathrm{grow},\mathrm{proj}\}$ by sampling the round $j$ according to the weights of Eq.~\eqref{eq:missing}. Set $\alpha=2^{-\lceil\log(b_R T)\rceil}\in[\frac{1}{2b_R T},\frac{1}{b_R T}]$. The combined distinguisher $\mathcal D_i$ performs up to $N$ independent Bernoulli($\alpha$) experiments, each checking whether $\lceil\log(b_R T)\rceil$ independent uniform bits are all zero. On the first success at step $u$, it runs $\mathcal D_{i,j}$ with $j=N-u$ local trials, and it rejects if no step succeeds. By linearity of expectation, $\mathcal D_i$ has acceptance-probability difference
\[
 \Delta_i:=\E_O[\Delta_{\mathcal D_i}(O)]=\sum_{j=0}^{N-1}\alpha(1-\alpha)^{N-1-j}\Delta_{i,j}
\]
and distinguishing advantage $|\Delta_i|$ over a random table. When $\alpha=1$, success is certain at the first step and $\Delta_i=\Delta_{i,N-1}$.

Finally, we iterate Eq.~\eqref{eq:missing} to bound $p_N$. Since $\Phi_j\ge0$, replacing the contraction factor in Eq.~\eqref{eq:missing} by $1-\alpha\ge 1-1/(b_R T)$ preserves the upper bound. Iterating this recurrence weights each round's difference $\Delta_{i,j}$ by $(1-\alpha)^{N-1-j}$, so each weighted sum equals $\Delta_i/\alpha$, while the weights on a constant error term sum to at most $1/\alpha$. Only at this point do we take absolute values. Using $\Phi_0\le b_R$, $1/\alpha\le 2b_R T$, $(1-\alpha)^N\le e^{-\lambda}$, and $L=S+\lambda+1$ for the $S$-bit encoding gives
\begin{equation}\label{eq:extraction}
\begin{aligned}
 p_N\le\Phi_N
 &\le b_R e^{-\lambda}+2b_R T(|\Delta_{\mathrm{grow}}|+2\epsilon)\\
 &\quad +2b_R(|\Delta_{\mathrm{cov}}|+|\Delta_{\mathrm{proj}}|+2^{-\lambda-1}+2^{-\lambda}).
\end{aligned}
\end{equation}
Each combined distinguisher $\mathcal D_i$ is uniform and makes polynomially many oracle queries with unrestricted local computation. Lemma~\ref{lem:averaged} therefore makes $|\Delta_{\mathrm{cov}}|,|\Delta_{\mathrm{grow}}|,|\Delta_{\mathrm{proj}}|$ and $\epsilon$ negligible. Hence $p_N\le\negl(\lambda)$.
\end{proof}

\section{Uniform Scalars over Fields and Rings}\label{sec:rings}

\subsection{A Uniform Scalar on a Subset of a Field}\label{sec:field-positive}

For a field and $g\ne0$, each prediction $(g,z)$ matches at most one scalar. Corollary~\ref{cor:bb} already establishes necessity for uniform $x$ on $X$ without computing inverses. For sufficiency given only sampling access, let $P(\lambda)\ge1$ be an integer-valued polynomial eventually bounding $m=|X|$, and output $\emptyset$ if any sampler call below fails. First collect $\lambda P$ independent samples from $X$: conditioned on sampler success, some element of $X$ fails to be sampled with probability at most $m(1-1/m)^{\lambda P}\le P e^{-\lambda}$ for sufficiently large $\lambda$. Next sample $b_R$ groups of $\lambda$ independent uniform field elements. Since every proper additive subgroup contains at most half the field, each group fails to enlarge a proper generated subgroup with probability at most $2^{-\lambda}$, and each strict enlargement at least doubles the subgroup size, so $(\F_q,+)$ fails to be generated with probability at most $b_R 2^{-\lambda}$. Across $\lambda(P+b_R)$ calls, sampler failures add only negligible failure probability. Outputting $(g,ug)$ for every sampled $u\in X$ and every sampled $g\in\F_q$ covers every $x\in X$ whenever the first samples include all of $X$ and the field samples generate $(\F_q,+)$, so Theorem~\ref{thm:lists} establishes Informal Theorem~\ref{inf:field}.

\subsection{The Threshold for a Uniform Scalar on a Ring}

For each integer $t\ge 1$, define $J_t=\langle g\in R:|Rg|\le t\rangle_+$, set $J_0=\{0\}$, and define $K_R=\min\{t\ge 1:J_t=R\}$. Since $1\in R$ implies $g\in Rg$ and $R\ne\{0\}$, we have $\{0\}=J_0=J_1\subseteq\cdots\subseteq J_{|R|}=R$ and $2\le K_R\le |R|\le 2^{b_R}$.

\begin{theorem}[Uniform scalars on finite rings]\label{thm:ring-class}
Assume the representation, sampling, and index conditions of Section~\ref{sec:vole}, and let $x$ be uniform on $R$. In either the fully black-box or semi-black-box model of Section~\ref{sec:reduction-convention}, an efficient VOLE-PCF from PRFs secure under Definition~\ref{def:vole-pcf} exists if and only if $K_R$ is eventually bounded by a polynomial in $\lambda$. Necessity holds also for OWFs and doubling PRGs, whereas sufficiency achieves the stronger fully black-box guarantee without a supplied decomposition of $R$.
\end{theorem}
\begin{proof}
For necessity, Theorem~\ref{thm:lists} gives an oracle-free uniform PPT generator of a prediction list $\mathcal L$ of size at most an integer-valued polynomial $D(\lambda)\ge1$ covering an independent uniform scalar with overwhelming probability. If $K_R$ has no eventual polynomial bound, infinitely many parameters satisfy $K_R>2D$, making $J_{2D}$ proper. Coverage of $x$ by any $|\mathcal L|\le D$ then requires a matching pair $(g,z)$ with $g\notin J_{2D}$. Since $|Rg|>2D$, each such pair matches with probability $<1/(2D)$, so for each fixed list and uniform $x\in R$, a union bound gives $\Prb[H_x(\mathcal L)=R]<1/2$. The same bound holds after averaging over the generator, a contradiction. Sufficiency follows from Lemma~\ref{lem:split} and Theorem~\ref{thm:lists}.
\end{proof}

\begin{lemma}[Values of $K_R$ for standard ring families]\label{lem:ring-formulas}
For fields and matrix rings we have $K_{\F_q}=q$ and $K_{M_d(\F_q)}=q^d$ for $d\ge1$. For $N=\prod_{i=1}^k p_i^{e_i}\ge 2$ with distinct primes $p_i$ and $e_i\ge1$, we have $K_{\mathbb Z/N\mathbb Z}=\max_i p_i^{e_i}$.
\end{lemma}
\begin{proof}
Over $\F_q$, every nonzero $g$ has $|Rg|=q$, giving $K_{\F_q}=q$.

For $R=\mathbb Z/N\mathbb Z$ with $M=\max_i p_i^{e_i}$, the Chinese remainder theorem supplies elements $u_i$ equal to $1$ in component $i$ and $0$ elsewhere, satisfying $|Ru_i|=p_i^{e_i}\le M$ and $\sum_i u_i=1$, which is an additive generator of $R$, so $K_R\le M$. Conversely, taking $i$ with $p_i^{e_i}=M$, any $g$ with $p_i\nmid g$ has $|Rg|=N/\gcd(N,g)$ divisible by $M$, so $J_{M-1}\subseteq p_iR\ne R$ and $K_R=M$.

Over $R=M_d(\F_q)$, a rank-$r$ matrix $g$ has $|Rg|=q^{dr}$, because every row of a product ranges over the row space of $g$. Hence $J_{q^d-1}=\{0\}$. Let $q=p^s$ and let $\beta_1,\ldots,\beta_s$ be an $\F_p$-basis of $\F_q$. The rank-$1$ matrices $\beta_k E_{ij}$ for $k\in[s]$ and $i,j\in[d]$ have left-ideal size $q^d$ and generate $(R,+)$, proving $K_R=q^d$.
\end{proof}

\Needspace{10\baselineskip}
\subsection{Splitting Rings without a Decomposition}\label{sec:split}

\begin{lemma}[Decomposition-free covering list]\label{lem:split}
Assume the representation and uniform-sampling conditions of Section~\ref{sec:vole}, and let $P(\lambda)\ge 2$ be an integer-valued polynomial computable in uniform polynomial time such that $K_R\le P(\lambda)$ for all sufficiently large $\lambda$. Then an oracle-free uniform PPT algorithm requiring no supplied decomposition of $R$ outputs a list $\mathcal L\subseteq R^2$ of size at most $b_R P(\lambda)^2$ such that $\Prb_{\mathcal L}[\forall x\in R:\; H_x(\mathcal L)=R]\ge 1-\negl(\lambda)$.
\end{lemma}
\begin{proof}
Let $P=P(\lambda)$ be fixed as part of the algorithm for the family. Primitive idempotents enter only in the analysis, whereas the algorithm needs only to find summands of size at most $P$. For Steps~1--2, assume $\lambda$ is large enough that $K_R\le P$, fix a nonzero idempotent $e\in R$, and set $C=eRe$ with identity $e$, where powers in $C$ use $u^0=e$.

\emph{Step 1. Idempotent powering.}
A nonzero idempotent is \emph{primitive} if it is not a sum of two nonzero orthogonal idempotents. Decompose $e=f_1+\cdots+f_t$ into pairwise orthogonal primitive idempotents in $C$, which is always possible because repeatedly splitting reducible idempotents $f=h+k$ strictly shrinks $Cf=Ch\oplus Ck$. Each $f_j$ satisfies $ef_j=f_je=f_j$, so $C_j:=f_jCf_j=f_jRf_j$ has identity $f_j$ and no other nonzero idempotent.

By eventual periodicity of powers in finite sets, every $y\in C_j$ has an idempotent power in $\{0,f_j\}$, so every nonunit is nilpotent. Because one-sided inverses in finite rings are two-sided, nonunits are closed under addition: if $(a+b)c=f_j$ for nonunits $a,b$, then $ac$ is nilpotent so $bc=f_j-ac$ is a unit by the finite geometric sum, contradicting that $b$ is a nonunit.

Since $J_P=R$, we can express $f_j=\sum_i g_i$ with $|Rg_i|\le P$, which gives $f_j=\sum_i f_jg_if_j$. Thus some summand $f_jg_if_j$ is a unit in $C_j$, say $vf_jg_if_j=f_j$, so $Rf_j\subseteq Rg_if_j$ and
\[
 |Rf_j|\le |Rg_if_j|\le |Rg_i|\le P.
\]
Thus for any $u\in C$, the sequence $f_j,uf_j,u^2f_j,\ldots\in Rf_j$ satisfies $u^{k_0}f_j=u^{k_0+p_0}f_j$ with $0\le k_0<k_0+p_0\le P$. Because $P!\ge P>k_0$ and $p_0\mid P!$, we obtain $u^{P!}f_j=u^{2\cdot P!}f_j$, and summing over $j$ gives $u^{P!}=(u^{P!})^2$.

\emph{Step 2. Splitting a large left ideal.}
Suppose $|Re|>P$. If $C$ had a unique maximal left ideal $\mathfrak m$, every $w\in C\setminus\mathfrak m$ would satisfy $Cw=C$, so expressing $e=\sum_i eg_ie$ with $|Rg_i|\le P$ would give some $eg_ie\notin\mathfrak m$, say $veg_ie=e$, and $|Re|\le |Rg_i|\le P$, a contradiction. Thus $C$ has distinct maximal left ideals $I,J$. Moreover, for any maximal left ideal $I$, choosing $g$ with $|Rg|\le P$ and $ege\notin I$ gives $I+C(ege)=C$ by maximality, so
\[
 |C/I|\le |C(ege)|=|eR(ege)|\le |Rege|\le |Reg|\le |Rg|\le P.
\]

Because $I+J=C$, $u\mapsto(u+I,u+J)$ maps the additive group of $C$ onto $(C/I)\times(C/J)$, so uniform $u\in C$ lies in $(e+I)\cap J$ with probability $1/(|C/I|\cdot|C/J|)\ge P^{-2}$. For any such $u$,
\[
 u^{P!}-e=\left(\sum_{h=0}^{P!-1}u^h\right)(u-e)\in I,
 \qquad u^{P!}\in J.
\]
Since $e\notin I\cup J$, Step~1 implies that $u^{P!}$ and $e-u^{P!}$ are nonzero orthogonal idempotents summing to $e$.

\emph{Step 3. Constructing the list.}
Start with the active queue $E=(1)$ and completed leaves $\mathcal F=\emptyset$, aborting with $\emptyset$ if the number of processed nodes exceeds $2b_R-1$ or $|E|+|\mathcal F|>b_R$. Each sample of $r$ below uses the bounded uniform sampler for $R$, defaulting to $0$ on failure.

While $E\ne\emptyset$, pop $e$ and collect the distinct products $re$ in $D_e$ using $T_0=\lambda(P+1)^2$ samples $r$. If $|D_e|\le P$, add $(e,D_e)$ to $\mathcal F$. Otherwise, try up to $\lambda P^2$ times to split $e$: in each attempt, sample $r$, set $u=ere$, and compute $e_1=u^{P!}$. On the first trial with $e_1^2=e_1$ and $e_1\notin\{0,e\}$, push $e_1$ and $e-e_1$ onto $E$, and abort with $\emptyset$ if all trials fail. Once $E=\emptyset$, output $\mathcal L=\{(g,z)\mid (e,D_e)\in\mathcal F,\ g,z\in D_e\}$.

To compute $u^{P!}$, start with $u_0=u$ and set $u_{k-1}=u_{k-2}^k$ for $k=2,\ldots,P$ by binary exponentiation. This uses $O(P\log P)$ ring multiplications without storing $P!$.

\emph{Step 4. Bounding the tree and running time.}
Initially $R=R1$, completing a leaf preserves the direct sum, and each split replaces $Re$ by $Re_1\oplus R(e-e_1)$, because $e_1\in eRe$ and the children are orthogonal idempotents summing to $e$. Thus at every stage the active and completed nodes form a direct sum decomposition of $R$. Because each summand has at least~$2$ elements, $|E|+|\mathcal F|\le\log|R|\le b_R$. Each split adds~$1$ to this count and creates~$2$ nodes, so the tree has at most $2b_R-1$ nodes and $|\mathcal L|\le b_RP^2$, ensuring uniform polynomial running time for every $\lambda$, even below the threshold where $K_R\le P$.

\emph{Step 5. Bounding the failure probability.}
Coupling the polynomially many bounded samples to exact uniform samples adds negligible failure probability. Assuming $K_R\le P$ and conditioning on the history upon reaching any node $e$, the maps $r\mapsto re$ and $r\mapsto ere$ send uniform $r\in R$ to uniform elements on $Re$ and $eRe$.

For a node with $|Re|>P$, dividing $T_0$ into $P+1$ blocks of $\lambda(P+1)$ samples shows that seeing at most $P$ distinct elements requires some block to start with at most $P$ distinct elements and add none, while Step~2 bounds the probability that all $\lambda P^2$ splitting trials fail by $(1-P^{-2})^{\lambda P^2}\le e^{-\lambda}$. For a leaf with $|Re|\le P$, a union bound controls the event $D_e\ne Re$. Summarizing the two sampling bounds,
\[
 \Prb[|D_e|\le P]\le (P+1)\!\left(1-\frac{1}{P+1}\right)^{\lambda(P+1)}\le (P+1)e^{-\lambda}
 \quad\text{for } |Re|>P,
\]
\[
 \Prb[D_e\ne Re]\le P\!\left(1-\frac{1}{P}\right)^{\lambda(P+1)^2}\le Pe^{-\lambda}
 \quad\text{for } |Re|\le P.
\]

Taking a union bound over at most $2b_R-1$ nodes shows that with overwhelming probability $D_e=Re$ holds at all leaves, so $xg\in Re=D_e$ for every $x\in R$ and $g\in D_e$, giving $H_x(\mathcal L)=R$ simultaneously for all $x\in R$.
\end{proof}

\Needspace{12\baselineskip}
\section{Relativized Separations via \texorpdfstring{$\mathsf{TQBF}$}{TQBF}}\label{sec:oracle-separation}

Let $F$ be a random length-preserving function, with independent uniform restrictions $F_n:\{0,1\}^n\to\{0,1\}^n$ for $n\ge1$, and give all algorithms the common oracle $\mathcal H=(F,\mathsf{TQBF})$. We use the standard security notions of Definitions~\ref{def:owf}--\ref{def:prf} and~\ref{def:vole-pcf} against uniform PPT adversaries with access to the same fixed $\mathcal H$. The reduction conventions of Section~\ref{sec:reduction-convention} do not apply here. Because the adversary now sees a \emph{fixed} table $F$ rather than an expectation over a random table, we first learn a short record of frequently queried entries, using it both to select a test with a large conditional expectation and to guarantee concentration around that expectation.

\subsection{Heavy-Query Learning and Concentration}\label{sec:heavy-query}

Fix $\lambda$ and a uniform PPT experiment $\mathcal E$ making at most $q_0=q_0(\lambda)\ge1$ queries to $F$ of length at most a polynomial $\ell_{\max}(\lambda)$, where only queries to $F$ enter the random table while $\mathsf{TQBF}$ is fixed independently of $F$ and evaluated internally in polynomial space. For a polynomial-size partial table $V_0$ and an unrecorded input $u$ of length at most $\ell_{\max}$, let $p_{\mathcal E}(u\mid V_0)$ be the probability that $\mathcal E$ queries $u$ on a uniform extension of $V_0$, over both the extension and the randomness of $\mathcal E$, adapting the learning method of~\cite{BM09,MP12} with a fixed PSPACE oracle~\cite{MMNPS16}.

\paragraph{Learning a Record.}
Fix a polynomial-bit rational threshold $\theta\in(0,1)$ with polynomially bounded reciprocal. Starting from $V_0=\emptyset$, the learner uses $\mathsf{TQBF}$ prefix search to find the lexicographically first unrecorded $u$ with $p_{\mathcal E}(u\mid V_0)\ge\theta$: if none exists, it stops normally, and otherwise it queries $F(u)$, adds $(u,F(u))$ to $V_0$, and repeats until either no such input remains or the cap of $K_{\max}=\lceil\lambda^2 q_0/\theta\rceil$ additions is reached.

To implement each prefix test in polynomial space without querying $F$, we simulate one branch using $V_0$ and cached uniformly sampled answers elsewhere, padding random bits and lazily sampled answers to a pre-allocated polynomial budget. For the ideal samples used below, we reserve independent sampler blocks indexed by sampler type, either $\chi$ or uniform on $R$, and invocation number up to the worst-case bound, conditioning every reserved ideal block on success. Conditioning even on unread blocks guarantees that conditioning factors across blocks and preserves the exact conditional distribution after every adaptive history, while samplers run by candidate algorithms retain their failure behavior. Counting successful branches and denominators with polynomial-bit integers and reusing workspace across branches, candidates, and $\mathsf{TQBF}$ calls reduces all prefix tests and conditional-probability comparisons to $\mathsf{TQBF}$. If a required ideal sampler ever has zero successful strings, which can occur at only finitely many $\lambda$, the procedure returns~$0$.

To analyze termination, let $\Psi(V_0)$ be the expected number of distinct $F$-queries of $\mathcal E$ outside $\operatorname{dom}V_0$ on a uniform extension. Learning $u$ decreases $\Psi$ by $p_{\mathcal E}(u\mid V_0)\ge\theta$ in expectation over $F(u)\mid V_0$, so since $\Psi(\emptyset)\le q_0$ and $\Psi$ stays nonnegative, the expected number of additions is at most $q_0/\theta$ and Markov's inequality in Lemma~\ref{lem:prob-ineq} bounds the probability of reaching $K_{\max}$ by $\lambda^{-2}$. Because the learner's deterministic choices can be replayed from its final record, Lemma~\ref{lem:random-table-transcript} implies that all unrecorded entries remain independent and uniform conditioned on that record. Whenever the learner stops normally before the cap, its final record $V_0$ also satisfies $p_{\mathcal E}(u\mid V_0)<\theta$ for every unrecorded input $u$ in the query range.

\begin{lemma}[Conditional variance under bounded heavy queries]\label{lem:concentration}
Let $\mathcal E^F(r)$ be a $\{0,1\}$-valued experiment making at most $q_0$ queries to $F$, and fix $V_0$ such that every $u\notin\operatorname{dom} V_0$ has query probability at most $\theta$ in $\mathcal E^{F'}(r)$ over $r$ and uniform $F'$ extending $V_0$. Setting $p(F)=\Prb_r[\mathcal E^F(r)=1]$, we have $\operatorname{Var}_{F\mid V_0}[p(F)]\le q_0\theta$.
\end{lemma}
\begin{proof}
Fix $V_0$, let $F$ be a uniform extension, and set $\mu=\E[p(F)\mid V_0]$. On independent random strings $r_1,r_2$, set $B_i=\mathcal E^F(r_i)$, so $\E[B_1 B_2\mid V_0]=\E[p(F)^2\mid V_0]$.

Let $Z_1$ record the first run's random string, queries, replies, and output, let $Q_1$ be its distinct queries outside $\operatorname{dom}V_0$, and form $\widetilde F$ by replacing the entries on $Q_1$ with independent uniform answers. Applying Lemma~\ref{lem:random-table-transcript} to the unrecorded entries conditional on $V_0$, the unseen entries retain their original distribution given $(V_0,Z_1)$, so $\widetilde F$ follows the uniform extension distribution independently of $Z_1$ given $V_0$, giving $\E[B_1\widetilde B_2\mid V_0]=\mu^2$ for $\widetilde B_2=\mathcal E^{\widetilde F}(r_2)$.

Because the two $r_2$-runs agree until $\mathcal E^{\widetilde F}(r_2)$ queries an input in $Q_1$, a union bound gives
\begin{align*}
 \operatorname{Var}_{F\mid V_0}[p(F)]
 &=\E[B_1(B_2-\widetilde B_2)\mid V_0]\\
 &\le\Prb[B_2\ne\widetilde B_2\mid V_0]
 \le \E[|Q_1|\theta\mid V_0]\le q_0\theta .\qedhere
\end{align*}
\end{proof}

Lemma~\ref{lem:concentration} can also be deduced from the two-function decision-tree inequality of O'Donnell et al.~\cite{OSSS05} by fixing the randomness of two runs independently, using the discrete metric on Boolean outputs, and averaging over that randomness. We include the short coupling proof above to keep the presentation self-contained.

\subsection{General Distributions and the Two Uniform Cases}

\begin{lemma}[Primitives relative to $\mathcal H$]\label{lem:relative-primitives}
With probability~$1$ over $F$, OWFs, doubling PRGs, and PRFs exist relative to $\mathcal H=(F,\mathsf{TQBF})$ against uniform PPT $\mathcal H$-adversaries.
\end{lemma}
\begin{proof}
For this standalone OWF argument under Definition~\ref{def:owf}, let $\lambda$ be the security parameter. Fix a uniform PPT adversary $\mathcal M^{\mathcal H}$ making at most $Q(\lambda)\le(\lambda+1)^c$ queries to $F$ at parameter $\lambda$. At fixed $F$, let $p_{\mathcal M,\lambda}(F)$ be its probability of finding any $\lambda$-bit preimage when it receives $1^\lambda$ and $F_\lambda(z)$ for uniform $z\in\{0,1\}^\lambda$, over $z$ and the adversary's randomness. With all other lengths fixed, Lemma~\ref{lem:invert} applies at length $\lambda$ because $\mathsf{TQBF}$ is independent of $F_\lambda$, so averaging gives $\E_F[p_{\mathcal M,\lambda}(F)]\le 2(Q(\lambda)+1)2^{-\lambda}$. For every integer $d\ge1$, Markov's inequality in Lemma~\ref{lem:prob-ineq} gives $\Prb_F[p_{\mathcal M,\lambda}(F)\ge \lambda^{-d}]\le 2\lambda^d((\lambda+1)^c+1)2^{-\lambda}$, which is summable in $\lambda$. By the first Borel--Cantelli lemma in Lemma~\ref{lem:prob-ineq} and a union bound over countably many $(\mathcal M,d)$, almost surely $F$ is an OWF relative to $\mathcal H$, and Theorem~\ref{thm:relativizing-implications} gives doubling PRGs and PRFs.
\end{proof}

\begin{theorem}[Relativized separation for general distributions]\label{thm:relative-general}
Let $(R,\chi)$ be a uniformly specified, efficiently samplable scalar distribution on a nonzero finite associative ring with identity satisfying Section~\ref{sec:vole}. Suppose that no sequence of polynomial-size lists $(\mathcal L_\lambda)$ in $R^2$ covers $x\sim\chi$ with overwhelming probability. That is, for every polynomial $D(\lambda)$ there exists $c>0$ such that for infinitely many $\lambda$, every list $\mathcal L\subseteq R^2$ of size at most $D(\lambda)$ satisfies $\Prb_{x\sim\chi}[H_x(\mathcal L)\ne R]\ge\lambda^{-c}$. Then almost surely over $F$, no uniform PPT VOLE-PCF for $(R,\chi)$ relative to $\mathcal H=(F,\mathsf{TQBF})$ is secure against uniform PPT $\mathcal H$-adversaries.
\end{theorem}
\begin{proof}
Fix a uniform PPT candidate $(G,A,B)$ relative to $\mathcal H$. Only $F$-queries enter $V_G,V_B$ and the query bounds. As in Section~\ref{sec:extract}, fix a polynomial bound $S$ for the padded encoding of $(s_A,V_G)$ independent of batch length, enumerate a batch $I$ of $L=S+\lambda+1$ distinct indices, and bound distinct sender queries on $I$ by $T\ge1$. Return~$0$ below the enumeration threshold.

Take $N=2\lambda b_R T$ and an integer-valued polynomial $D$ bounding $NL$. At each $\lambda$, there exists a list of size at most $D(\lambda)$ minimizing the non-coverage probability, and by hypothesis this sequence of minima is not negligible. Hence there exist a fixed integer $c\ge1$ and an infinite set $\Lambda$ such that for every $\lambda\in\Lambda$, every such list fails to cover an independent scalar with probability at least $\lambda^{-c}$, and the adversary uses $c$ without testing membership in $\Lambda$.

To construct a uniform PPT $\mathcal H$-adversary, we first run the heavy-query learner before setup. Let $\mathcal E$ execute setup and both evaluations on $I$, the perturbed sender evaluation of Algorithm~\ref{alg:scalar}, and the receiver evaluation of Algorithm~\ref{alg:vector}, using the same position and substitution randomness as the tests. Fix a polynomial $q_0\ge1$ bounding total $F$-queries both in $\mathcal E$ and in each real or ideal branch after learning, and set
\[
 \eta'(\lambda):=\frac{\lambda^{-c}}{4b_R(3T+2)},\qquad
 \theta(\lambda):=\frac{\eta'(\lambda)^2}{32 q_0(\lambda)\lambda^2}.
\]
Before setup and the corruption choice, the adversary runs the learner of Section~\ref{sec:heavy-query} for $\mathcal E$ at threshold $\theta$, outputting a fixed bit if it reaches $K_{\max}$. In what follows, fix a final record $V_0$ of positive probability at which the learner stopped normally before the cap.

We analyze the adversary in two stages, first deriving conditional expectations over uniform extensions $F$ of $V_0$ and then applying Chebyshev's inequality to pass to a single fixed oracle $F$. Given $V_0$, the oracle $F$ is a uniform extension of $V_0$. Each local trial of Section~\ref{sec:extract} uses a separate fresh uniform extension simulated lazily and independently of $F$ and the other trials given $V_0$ without calling $F$, with its second sender run overriding the selected answer locally even when that input lies in $V_0$. For $Y\sim\chi$ independent of the list and the record, define
\[
 p_N(V_0)=\Prb[H_Y(\mathcal L_N)\ne R\mid V_0].
\]
Since $|\mathcal L_N|\le NL\le D(\lambda)$ for every outcome, $p_N(V_0)\ge\lambda^{-c}$ whenever $\lambda\in\Lambda$.

For $i\in\{\mathrm{cov},\mathrm{grow},\mathrm{proj}\}$, let $\mathcal D_i^{V_0}$ denote the combined distinguisher of Section~\ref{sec:extract} using these trials, and let $\Delta_i^{V_0}(F):=\Delta_{\mathcal D_i^{V_0}}(F)$ denote its real minus ideal acceptance probability at fixed $F$ in Experiment~\ref{exp:vole-pcf}. Its conditional expectation and the conditional expected correctness error are
\[
 \bar\Delta_i=\E[\Delta_i^{V_0}(F)\mid V_0],\qquad
 \bar\epsilon=\E[\epsilon(F)\mid V_0].
\]
To apply Eq.~\eqref{eq:extraction} conditionally on $V_0$, we check that all three comparisons and couplings persist. For the two scalar tests, the coverage comparison still uses an independent list, while in the ideal branch of the enlargement test, averaging over the real setup and a uniform extension of $V_0$ gives the new pairs the same distribution as the next local trial given $V_0$, conditionally independent of $(Y,\mathcal L_j)$, an identity that we use only for the conditional expectation over extensions.

For resampling and projected membership, given $(V_0,W)$, the inputs with fixed answers form $K'=\operatorname{dom}V_0\cup\operatorname{dom}V_G\cup\operatorname{dom}V_B$. The remaining entries are independent and uniform by Lemma~\ref{lem:random-table-transcript}, even after fixing the independently simulated list, so Lemmas~\ref{lem:adaptive} and~\ref{lem:elimination} apply with $K'$. The auxiliary single-entry resampling skips inputs in $K'$, whereas the enlargement test still substitutes at any selected position that exists, and the two correctness errors together contribute at most $2\bar\epsilon$ after averaging given $V_0$. In the projected membership test, using $\mathcal V(V_0\cup V_B,\tau)$ keeps the learned answers fixed, so the same $S$ bits encode $(s_A,V_G)$, the true candidate starts with the answers on $K'$ and uses fresh blocks elsewhere, and for a proper subgroup the ideal projected challenge remains uniform on at least $2^L$ possibilities with at most $2^S$ candidate projections.

Consequently, Eq.~\eqref{eq:missing} holds conditional on $V_0$, and with the same round weights Eq.~\eqref{eq:extraction} becomes, for $\lambda\in\Lambda$,
\nopagebreak
\[
\begin{aligned}
 \lambda^{-c}\le p_N(V_0)
 &\le b_R e^{-\lambda}+2b_R T(|\bar\Delta_{\mathrm{grow}}|+2\bar\epsilon)\\
 &\quad +2b_R(|\bar\Delta_{\mathrm{cov}}|+|\bar\Delta_{\mathrm{proj}}|+2^{-\lambda-1}+2^{-\lambda}).
\end{aligned}
\]
For sufficiently large $\lambda\in\Lambda$, the remaining error terms satisfy $b_R e^{-\lambda}+3b_R 2^{-\lambda}\le\lambda^{-c}/2$, so $\max\{|\bar\Delta_{\mathrm{cov}}|,|\bar\Delta_{\mathrm{grow}}|,|\bar\Delta_{\mathrm{proj}}|,\bar\epsilon\}\ge\eta'(\lambda)$.

Using the polynomial-space counting procedure of Section~\ref{sec:heavy-query} via $\mathsf{TQBF}$, the adversary computes all three conditional expectations $\bar\Delta_i$ and $\bar\epsilon$ without querying $F$: it enumerates $S$-bit candidates one at a time, checks consistency with $V_0\cup V_B$, simulates each retained candidate using $\tau$, and uses Lemma~\ref{lem:pspace-subgroup} for the coordinatewise membership checks on slope differences and the subgroup tests in all three comparisons. At every parameter where the learner stops normally, the adversary selects a quantity of maximum magnitude with fixed tie breaking, flips its output bit if necessary to make the conditional expectation nonnegative, chooses the corresponding corruption mode in Experiment~\ref{exp:vole-pcf} ($b=\mathsf{send}$ for coverage and enlargement, $b=\mathsf{recv}$ for projected membership, and $b=\mathsf{none}$ for the correctness check), requests $I$, and runs the selected test in that orientation.

Finally, we pass from this conditional expectation to a single fixed oracle $F$. Given $V_0$, the selected test and its orientation are fixed. For a fixed $F$ extending $V_0$, let $p_{\mathrm{real}}(F)$ and $p_{\mathrm{ideal}}(F)$ be the probabilities that $\mathsf{Real}^F$ and $\mathsf{Ideal}^F$ in Experiment~\ref{exp:vole-pcf}, respectively, return~$1$ for this oriented test. By our choice of test and orientation,
\[
 \E[p_{\mathrm{real}}(F)-p_{\mathrm{ideal}}(F)\mid V_0]
 =\max\{|\bar\Delta_{\mathrm{cov}}|,|\bar\Delta_{\mathrm{grow}}|,|\bar\Delta_{\mathrm{proj}}|,\bar\epsilon\}
 \ge \eta'(\lambda)
\]
for every sufficiently large $\lambda\in\Lambda$. To control fluctuations around this conditional expectation, we couple both branches to $\mathcal E$ using shared setup, position, and substitution randomness. Under this coupling, every $F$-query made after learning in either branch occurs in $\mathcal E$:
\begin{itemize}
\item Under sender corruption, the real reply uses $B$'s output and the ideal reply uses the deterministic $A$. Coverage adds no queries. Enlargement uses the same sender runs and substitution as $\mathcal E$.
\item Under receiver corruption, the real reply uses $A$'s output and the ideal reply uses $B$. Projected membership reruns $B$ and then simulates candidates locally.
\item Without corruption, real replies run $G,A,B$ and ideal replies make no $F$-queries.
\end{itemize}
Local trials, subgroup checks, and test selection add no $F$-queries, so each unrecorded input has conditional query probability at most $\theta$ in each branch. Lemma~\ref{lem:concentration} bounds each conditional variance by $q_0\theta$, giving $\operatorname{Var}_{F\mid V_0}[p_{\mathrm{real}}(F)-p_{\mathrm{ideal}}(F)]\le 4q_0\theta$.

For every sufficiently large $\lambda\in\Lambda$, Chebyshev's inequality in Lemma~\ref{lem:prob-ineq} therefore gives
\[
 \Prb_{F\mid V_0}\!\left[p_{\mathrm{real}}(F)-p_{\mathrm{ideal}}(F)<\eta'(\lambda)/2\right]
 \le \frac{16q_0\theta}{(\eta'(\lambda))^2}=\frac{1}{2\lambda^2}.
\]
Averaging over the final records of normal termination and adding at most $\lambda^{-2}$ for reaching the cap $K_{\max}$ produces a summable failure bound $<2\lambda^{-2}$ along $\Lambda$. By the first Borel--Cantelli lemma in Lemma~\ref{lem:prob-ineq}, almost surely the distinguishing advantage is at least $\eta'(\lambda)/2$ for all but finitely many $\lambda\in\Lambda$, contradicting security for the fixed candidate. A union bound over countably many uniform family descriptions and uniform PPT candidates completes the proof.
\end{proof}

\Needspace{11\baselineskip}
\begin{corollary}[Relativized separation for uniform fields and rings]\label{cor:relative-uniform}
With probability~$1$ over $F$, both statements hold relative to $\mathcal H=(F,\mathsf{TQBF})$:
\begin{enumerate}
\item For any uniformly specified field family $(\F_q,X)$ satisfying Section~\ref{sec:vole} with uniform $x\in X$ for which $m=|X|$ is not eventually bounded by a polynomial, no uniform PPT VOLE-PCF is secure against uniform PPT $\mathcal H$-adversaries.
\item For any uniformly specified finite associative ring family $R$ with identity satisfying Section~\ref{sec:vole} and uniform $x\in R$ for which $K_R$ is not eventually bounded by a polynomial, no uniform PPT VOLE-PCF is secure against uniform PPT $\mathcal H$-adversaries.
\end{enumerate}
\end{corollary}
\begin{proof}
Fix any polynomial size bound $D\ge1$. Over $\F_q$, each $(g,z)$ with $g\ne0$ matches at most one $x\in X$ while $g=0$ adds nothing to $H_x(\mathcal L)$, so every list of size at most $D$ fails with probability greater than $1/2$ whenever $m>2D$, which occurs infinitely often. Over uniform $x\in R$, the counting argument in Theorem~\ref{thm:ring-class} shows that every list of size at most $D$ fails with probability greater than $1/2$ whenever $K_R>2D$, which likewise occurs infinitely often. Because these bounds hold for all lists of size at most $D$, including nonuniform ones, Theorem~\ref{thm:relative-general} and a countable intersection over uniform families prove both claims. Indeed, using $1/2$ in place of $\lambda^{-c}$ gives threshold $1/[8b_R(3T+2)]$.
\end{proof}

\paragraph{Choosing a Covering List with the Common Oracle.}
If a nonuniform sequence of lists of size at most a polynomial $D(\lambda)$ covers an independent scalar with overwhelming probability, a PSPACE computation can find the lexicographically first list of size at most $D(\lambda)$ maximizing coverage over successful scalar-sampler strings using Lemma~\ref{lem:pspace-subgroup}, defaulting to $\emptyset$ if the denominator vanishes. Both parties can recover this maximizing list bit by bit in uniform PPT via $\mathsf{TQBF}$. Under the positive index-encoding assumption of Section~\ref{sec:vole}, Construction~\ref{con:list} with the PRF of Lemma~\ref{lem:relative-primitives} then gives a secure VOLE-PCF against uniform PPT $\mathcal H$-adversaries almost surely, without providing an oracle-free generator.

\section*{AI Usage Statement}

This work originated from the author's investigation of
the open questions raised by Ishai, Krawczyk, and
Rabin~\cite{IKR26} concerning VOLE correlation
compression from symmetric cryptography. The investigation initially focused on the limitations
of black-box constructions over large scalar domains. The author proposed the initial technical idea underlying the batch query lower bound
presented in Result~\ref{inf:field} of
Section~\ref{sec:results}.
Through successive rounds of interaction with
GPT-6.2 Sol and GPT-6.3 Astra, this initial idea was developed into
a broader study of VOLE-PCFs over finite fields and rings.
These generative AI tools were used to explore technical
approaches, develop and refine mathematical arguments and proofs,
and prepare and revise the manuscript.
The author directed the research, determined its scope
and objectives, and takes full responsibility for the
correctness, originality, and integrity of all results
presented and claimed in this work.

\Needspace{8\baselineskip}

\Needspace{10\baselineskip}
\appendix

\section{Model Conventions and PSPACE Subgroup Testing}\label{app:details}

\paragraph{Normalization on Arbitrary Tables.}
In both experiments, the public resource bounds apply to all admissible inputs, candidate seeds, and substituted replies, with malformed seeds or outputs replaced by deterministic canonical defaults of the required lengths and simulations halted at their time bounds, and all bounds are polynomial for efficient candidates. Receiver evaluations are normalized identically by taking the scalar from $i_1$ in a fixed batch or from the first request in an adaptive session and defaulting invalid scalars to~$0$. This defines a single scalar for the whole batch or session even if the unnormalized scalar on an arbitrary table varies with the index, while leaving valid executions unchanged.

\paragraph{Index and Record Encodings.}
For indices given as canonical bounded bit strings, prefixing the length and padding yields the injection of Section~\ref{sec:vole}. If an index has several names, all must share one image and cache entry, while the request-length bound counts all transmitted bits. The record decoder recovers $(s_A,V_G)$, namely the sender seed and a canonical table of all distinct setup inputs and answers with their lengths, using no oracle calls for parsing or consistency checks, with $S$ measuring the padded length after any lossless compression.

\Needspace{12\baselineskip}
\begin{lemma}[PSPACE subgroup reachability]\label{lem:pspace-subgroup}
Assume the uniform ring representation of Section~\ref{sec:vole}. There exists a PSPACE algorithm that, given $1^\lambda$, a polynomial-size list $U\subseteq R$, and $h\in R$, decides whether $h\in\langle U\rangle_+$ and whether $\langle U\rangle_+=R$.
\end{lemma}
\begin{proof}
Using Savitch's midpoint recursion~\cite{Savitch70}, set $S_U=U\cup(-U)\cup\{0\}$, which is decidable in polynomial time, let $\mathsf{Reach}(u,v,0)$ test $v-u\in S_U$, and for $k\ge1$ accept iff $\exists w\in R:\; \mathsf{Reach}(u,w,k-1)\land\mathsf{Reach}(w,v,k-1)$. By induction, $\mathsf{Reach}(u,v,k)$ holds iff $v-u$ is a sum of at most $2^k$ elements of $S_U$. Because any shortest sum for $h\in\langle U\rangle_+$ has no repeated partial sum and thus uses at most $|\langle U\rangle_+|\le|R|\le 2^{b_R}$ terms, $h\in\langle U\rangle_+$ iff $\mathsf{Reach}(0,h,b_R)$ accepts. Enumerating midpoints and target elements by canonical encoding reuses space across recursive calls, giving stack depth $b_R$ with $O(b_R)$ bits per frame and polynomial total space for validity checks and ring arithmetic. Universal quantification over valid $h\in R$ then decides $\langle U\rangle_+=R$ in PSPACE.
\end{proof}


\begin{thebibliography}{99}

\bibitem{ADV26}
B.~Alon, I.~Dinur, and M.~Venkitasubramaniam.
\newblock Lower bounds on black-box constructions of pseudorandom functions.
\newblock In \emph{Advances in Cryptology -- CRYPTO 2026}, pages 159--189, 2026. Full version, \href{https://eprint.iacr.org/2026/1192}{ePrint~2026/1192}.

\bibitem{BBF13}
P.~Baecher, C.~Brzuska, and M.~Fischlin.
\newblock Notions of black-box reductions, revisited.
\newblock Cryptology ePrint Archive, \href{https://eprint.iacr.org/2013/101}{ePrint~2013/101}, 2013.

\bibitem{BDK+11}
B.~Barak, Y.~Dodis, H.~Krawczyk, O.~Pereira, K.~Pietrzak, F.-X.~Standaert, and Y.~Yu.
\newblock Leftover hash lemma, revisited.
\newblock Cryptology ePrint Archive, \href{https://eprint.iacr.org/2011/088}{ePrint~2011/088}, 2011.

\bibitem{BM09}
B.~Barak and M.~Mahmoody-Ghidary.
\newblock Merkle puzzles are optimal --- an {$O(n^2)$}-query attack on any key exchange from a random oracle.
\newblock In {\em Advances in Cryptology -- CRYPTO 2009}, pages 374--390, 2009.

\bibitem{BP24}
M.~Barcau and V.~Pa\c{s}ol.
\newblock Computing primitive idempotents in finite commutative rings and applications.
\newblock \href{https://doi.org/10.1016/j.jsc.2023.102294}{\emph{Journal of Symbolic Computation}, 123:102294, 2024}.

\bibitem{BBGHIN21}
F.~Benhamouda, E.~Boyle, N.~Gilboa, S.~Halevi, Y.~Ishai, and A.~Nof.
\newblock Generalized pseudorandom secret sharing and efficient straggler-resilient secure computation.
\newblock Cryptology ePrint Archive, \href{https://eprint.iacr.org/2021/1223}{ePrint~2021/1223}, 2021.

\bibitem{BBLM05}
S.~Boucheron, O.~Bousquet, G.~Lugosi, and P.~Massart.
\newblock Moment inequalities for functions of independent random variables.
\newblock {\em Annals of Probability}, 33(2):514--560, 2005.

\bibitem{BCGI18}
E.~Boyle, G.~Couteau, N.~Gilboa, and Y.~Ishai.
\newblock Compressing vector {OLE}.
\newblock In \emph{ACM CCS 2018}, pages 896--912, 2018. \href{https://doi.org/10.1145/3243734.3243868}{doi:10.1145/3243734.3243868}.

\bibitem{BCGIKS19}
E.~Boyle, G.~Couteau, N.~Gilboa, Y.~Ishai, L.~Kohl, and P.~Scholl.
\newblock Efficient pseudorandom correlation generators: Silent {OT} extension and more.
\newblock In {\em Advances in Cryptology -- CRYPTO 2019}, pages 489--518, 2019.

\bibitem{BCGIKS20}
E.~Boyle, G.~Couteau, N.~Gilboa, Y.~Ishai, L.~Kohl, and P.~Scholl.
\newblock Correlated pseudorandom functions from variable-density {LPN}.
\newblock In \href{https://doi.org/10.1109/FOCS46700.2020.00103}{\emph{IEEE FOCS 2020}}, pages 1069--1080, 2020. Full version, \href{https://eprint.iacr.org/2020/1417}{ePrint~2020/1417}.

\bibitem{BCMRS25}
L.~Braun, G.~Couteau, K.~Melissaris, M.~Riahinia, and E.~Sadeghi.
\newblock Fast pseudorandom correlation functions from sparse {LPN}.
\newblock In \emph{Advances in Cryptology -- ASIACRYPT 2025}, pages 439--473, 2025. Full version, \href{https://eprint.iacr.org/2025/1644}{ePrint~2025/1644}.

\bibitem{CL26}
I.~Cascudo and X.~Liu.
\newblock Subring {VOLE} over {Galois} rings with applications to {ZK} over $\mathbb Z_{p^k}$.
\newblock In \href{https://doi.org/10.1007/978-3-032-45166-8_10}{\emph{Advances in Cryptology -- ASIACRYPT 2026, Part IV}}, LNCS 17325, pages 284--314, 2026. Full version, \href{https://eprint.iacr.org/2026/1864}{ePrint~2026/1864}.

\bibitem{CKMSSY26}
G.~Couteau, A.~Koch, N.~Melissaris, P.~Scholl, S.~Servan-Schreiber, and X.~Ye.
\newblock On compressing non-additive correlations.
\newblock In \emph{Theory of Cryptography -- TCC 2026}, pages 143--176, 2026. Full version, \href{https://eprint.iacr.org/2026/255}{ePrint~2026/255}.

\bibitem{CM26}
G.~Couteau and F.~Migliaro.
\newblock On Pseudorandom Correlation Functions for {Vector-OLE} from Random Oracles.
\newblock Cryptology ePrint Archive, \href{https://eprint.iacr.org/2026/3597}{ePrint~2026/3597}, 2026.

\bibitem{CDI05}
R.~Cramer, I.~Damg\aa rd, and Y.~Ishai.
\newblock Share conversion, pseudorandom secret-sharing and applications to secure computation.
\newblock In {\em Theory of Cryptography -- TCC 2005}, pages 342--362, 2005.

\bibitem{DLMM11}
D.~Dachman-Soled, Y.~Lindell, M.~Mahmoody, and T.~Malkin.
\newblock On the black-box complexity of optimally-fair coin tossing.
\newblock In {\em Theory of Cryptography -- TCC 2011}, pages 450--467, 2011.

\bibitem{DY13}
Y.~Dodis and Y.~Yu.
\newblock Overcoming weak expectations.
\newblock In {\em Theory of Cryptography -- TCC 2013}, pages 1--22, 2013. \href{https://cs.nyu.edu/~dodis/ps/weak-expe.pdf}{Full version}.

\bibitem{DKRS26}
A.~Dutta, L.~Kohl, L.~Roy, and P.~Scholl.
\newblock New pseudorandom correlation functions and exponent {VRFs} from {DCR}.
\newblock In \href{https://doi.org/10.1007/978-3-032-45166-8_5}{\emph{Advances in Cryptology -- ASIACRYPT 2026, Part IV}}, LNCS 17325, pages 130--156, 2026. Full version, \href{https://eprint.iacr.org/2026/2030}{ePrint~2026/2030}.

\bibitem{EG00}
W.~Eberly and M.~Giesbrecht.
\newblock Efficient decomposition of associative algebras over finite fields.
\newblock \href{https://doi.org/10.1006/jsco.1999.0308}{\emph{Journal of Symbolic Computation}, 29(3):441--458, 2000}.

\bibitem{GMMM18}
S.~Garg, M.~Mahmoody, D.~Masny, and I.~Meckler.
\newblock On the round complexity of {OT} extension.
\newblock In {\em Advances in Cryptology -- CRYPTO 2018}, pages 545--574, 2018. Full version, \href{https://eprint.iacr.org/2017/1187}{ePrint~2017/1187}.

\bibitem{GI99}
N.~Gilboa and Y.~Ishai.
\newblock Compressing cryptographic resources.
\newblock In {\em Advances in Cryptology -- CRYPTO 1999}, pages 591--608, 1999.

\bibitem{GGM86}
O.~Goldreich, S.~Goldwasser, and S.~Micali.
\newblock How to construct random functions.
\newblock {\em Journal of the ACM}, 33(4):792--807, 1986.

\bibitem{HLOW24}
M.~Hajiabadi, R.~Langrehr, A.~O'Neill, and M.~Wang.
\newblock On the black-box complexity of private-key inner-product functional encryption.
\newblock In \emph{Theory of Cryptography -- TCC 2024}, pages 318--343, 2024. Full version, \href{https://eprint.iacr.org/2024/1877}{ePrint~2024/1877}.

\bibitem{Hasler26}
S.~Hasler.
\newblock Beyond {DCR}: {HSS} and {PCFs} from subgroup indistinguishability.
\newblock In \href{https://doi.org/10.1007/978-3-032-45166-8_1}{\emph{Advances in Cryptology -- ASIACRYPT 2026, Part IV}}, LNCS 17325, pages 3--34, 2026. Full version, \href{https://eprint.iacr.org/2026/2006}{ePrint~2026/2006}.

\bibitem{HILL99}
J.~H\aa stad, R.~Impagliazzo, L.~A.~Levin, and M.~Luby.
\newblock A pseudorandom generator from any one-way function.
\newblock {\em SIAM Journal on Computing}, 28(4):1364--1396, 1999.

\bibitem{IKR26}
Y.~Ishai, H.~Krawczyk, and T.~Rabin.
\newblock Compressing correlations via secret replication: {PCFs} from symmetric cryptography.
\newblock In \href{https://doi.org/10.4230/LIPIcs.ITC.2026.7}{\emph{ITC 2026}}, LIPIcs 385, Article 7, 2026. Full version in~\cite{IKRfull}.

\bibitem{IKRfull}
Y.~Ishai, H.~Krawczyk, and T.~Rabin.
\newblock Compressing correlations via secret replication: {PCFs} from symmetric cryptography.
\newblock Full version of~\cite{IKR26}, \href{https://eprint.iacr.org/2026/1355}{ePrint~2026/1355}, 2026.

\bibitem{Kondi26}
Y.~Kondi.
\newblock Two-party {ECDSA} signing at constant communication overhead.
\newblock In \emph{Advances in Cryptology -- EUROCRYPT 2026}, pages 338--367, 2026. Full version, \href{https://eprint.iacr.org/2025/1813}{ePrint~2025/1813}.

\bibitem{KOR23}
Y.~Kondi, C.~Orlandi, and L.~Roy.
\newblock Two-round stateless deterministic two-party {Schnorr} signatures from pseudorandom correlation functions.
\newblock In \emph{Advances in Cryptology -- CRYPTO 2023}, pages 646--677, 2023. Full version, \href{https://eprint.iacr.org/2023/216}{ePrint~2023/216}.

\bibitem{MMP12}
M.~Mahmoody, H.~K.~Maji, and M.~Prabhakaran.
\newblock Limits of random oracles in secure computation.
\newblock \href{https://www.cs.purdue.edu/homes/hmaji/papers/MahmoodyMaPr12.pdf}{Full manuscript, May 16, 2012}.

\bibitem{MMNPS16}
M.~Mahmoody, A.~Mohammed, S.~Nematihaji, R.~Pass, and a.~shelat.
\newblock A note on black-box separations for indistinguishability obfuscation.
\newblock Cryptology ePrint Archive, \href{https://eprint.iacr.org/2016/316}{ePrint~2016/316}, 2016.

\bibitem{MP12}
M.~Mahmoody and R.~Pass.
\newblock The curious case of non-interactive commitments -- on the power of black-box vs.\ non-black-box use of primitives.
\newblock In {\em Advances in Cryptology -- CRYPTO 2012}, pages 701--718, 2012. Full version, \href{https://eprint.iacr.org/2012/523}{ePrint~2012/523}.

\bibitem{OSSS05}
R.~O'Donnell, M.~Saks, O.~Schramm, and R.~A.~Servedio.
\newblock Every decision tree has an influential variable.
\newblock In {\em IEEE FOCS 2005}, pages 31--39, 2005. Author version, \href{https://arxiv.org/abs/cs/0508071}{arXiv:cs/0508071}.

\bibitem{RTV04}
O.~Reingold, L.~Trevisan, and S.~Vadhan.
\newblock Notions of reducibility between cryptographic primitives.
\newblock In {\em Theory of Cryptography -- TCC 2004}, pages 1--20, 2004. \href{https://people.seas.harvard.edu/~salil/research/blackbox.pdf}{Author version with Definitions~2.3 and~2.4}.

\bibitem{Roy22}
L.~Roy.
\newblock {SoftSpokenOT}: Quieter {OT} extension from small-field silent {VOLE} in the {Minicrypt} model.
\newblock In {\em Advances in Cryptology -- CRYPTO 2022}, pages 657--687, 2022.

\bibitem{Savitch70}
W.~J.~Savitch.
\newblock Relationships between nondeterministic and deterministic tape complexities.
\newblock \href{https://doi.org/10.1016/S0022-0000(70)80006-X}{\emph{Journal of Computer and System Sciences}}, 4(2), pages 177--192, 1970.

\end{thebibliography}
\end{document}